\documentclass[twocolumn]{aastex701}
\journalinfo{Draft version December 17, 2026}
\usepackage{amsmath}
\usepackage{graphicx}

\makeatletter
\@ifclassloaded{aastex631}{%
  \RequirePackage{etoolbox}
  \patchcmd{\endacknowledgments}{\vbox{\unvbox\ackbox}}{\unvbox\ackbox}{}{}
  \let\legacyAuthor\author
  \def\author{\@ifnextchar[{\authorWithID}{\legacyAuthor}}
  \def\authorWithID[orcid=#1]{\legacyAuthor[#1]}
  \let\legacyEmail\email
  \renewcommand{\email}[2][]{\if\relax\detokenize{#1}\relax\else\legacyEmail{#2}\fi}
  \providecommand{\uat}[2]{\href{https://astrothesaurus.org/uat/#2}{#1}}
}{}
\makeatother

\shorttitle{Ultracool dwarfs in Roman slitless spectra}
\shortauthors{Tata et al.}

\newcommand{\je}{J_\mathrm{E}}
\newcommand{\ye}{Y_\mathrm{E}}
\newcommand{\he}{H_\mathrm{E}}
\newcommand{\ie}{I_\mathrm{E}}
\newcommand{\snw}{\mathrm{S/N}_\mathrm{w}}
\newcommand{\um}{\ensuremath{\,\mu\mathrm{m}}}

\newcommand{\NDetExp}{7175}%
\newcommand{\NDetExpGrism}{6655}%
\newcommand{\NFieldsPrism}{eight}%
\newcommand{\NFieldsGrism}{six}%
\newcommand{\NFields}{nine}%
\newcommand{\AreaAll}{8.85}%
\newcommand{\AreaPrism}{7.71}%
\newcommand{\AreaTwoRoll}{2.65}%
\newcommand{\AreaGrismOut}{1.13}%
\newcommand{\NExtractedM}{3.45}%
\newcommand{\NExtractedShort}{3.4}%
\newcommand{\NExtractedGrismM}{2.4}%
\newcommand{\NClassified}{570{,}000}%
\newcommand{\NSecure}{432}%
\newcommand{\NSecureT}{40}%
\newcommand{\NSecureNew}{356}%
\newcommand{\NSingle}{754}%
\newcommand{\NSecurePrismL}{69}%
\newcommand{\NSecurePrismT}{37}%
\newcommand{\NGrismAdd}{67}%
\newcommand{\NGrismUp}{45}%
\newcommand{\NNGCSecure}{37}%
\newcommand{\NSingleTRej}{26}%
\newcommand{\NSingleTDoubt}{two}%
\newcommand{\NTTable}{78}%
\newcommand{\NTTableFirst}{74}%
\newcommand{\ExpL}{65.9}%
\newcommand{\ExpT}{27.0}%
\newcommand{\ExpTShort}{27}%
\newcommand{\ExpLNoLoss}{75.2}%
\newcommand{\ExpTNoLoss}{29.3}%
\newcommand{\VolY}{8.1}%
\newcommand{\VolYGrism}{0.003}%
\newcommand{\VolYNGC}{0.54}%
\newcommand{\ExpY}{0.010}%
\newcommand{\RhoYLim}{0.37}%
\newcommand{\RhoYRatio}{300}%
\newcommand{\ConeY}{22}%
\newcommand{\VolYStatic}{12.3}%
\newcommand{\DegPerY}{500}%
\newcommand{\ExpTLate}{1.9}%
\newcommand{\NTypeCmp}{115}%
\newcommand{\TypeWithinTwo}{80}%
\newcommand{\TypeWithinOne}{62}%
\newcommand{\NSecWithGrism}{73}%
\newcommand{\NSecGrismAgree}{56}%
\newcommand{\NSecGrismDisagree}{17}%
\begin{document}

\title{Ultracool Dwarfs in the First Public Roman Slitless Spectra}

\author[orcid=0009-0005-1055-5848]{R. Tata}
\affiliation{Department of Physics and Astronomy, Ohio University, Athens, OH 45701, USA}
\email[show]{tatar@ohio.edu}

\author[orcid=0000-0002-1208-4833]{E. L. Mart\'{\i}n}
\affiliation{Instituto de Astrof\'{\i}sica de Canarias, E-38205 La Laguna, Tenerife, Spain}
\email{ege@iac.es}

\author[orcid=0000-0002-7084-487X]{H. Bouy}
\affiliation{Laboratoire d'Astrophysique de Bordeaux, Univ. Bordeaux, CNRS, B18N, all\'ee Geoffroy Saint-Hilaire, 33615 Pessac, France}
\email{herve.bouy@u-bordeaux.fr}

\author[orcid=0000-0002-5084-168X]{E. Martioli}
\affiliation{Laborat\'{o}rio Nacional de Astrof\'{\i}sica (LNA/MCTI), Rua dos Estados Unidos 154, 37504-364 Itajub\'{a}, MG, Brazil}
\email{emartioli@lna.br}

\author[orcid=0000-0003-2150-0787]{N. Vitas}
\affiliation{Instituto de Astrof\'{\i}sica de Canarias, E-38205 La Laguna, Tenerife, Spain}
\email{nikola.vitas.iac@gmail.com}

\author[orcid=0000-0002-4481-0094]{N. Phan-Bao}
\affiliation{Department of Physics, International University, VNU-HCM, Ho Chi Minh City, Vietnam}
\affiliation{Viet Nam National University Ho Chi Minh City, Vietnam}
\email{pbngoc@hcmiu.edu.vn}

\author[orcid=0000-0002-3612-8968]{N. Lodieu}
\affiliation{Instituto de Astrof\'{\i}sica de Canarias, E-38205 La Laguna, Tenerife, Spain}
\email{nlodieu@iac.es}

\author{N. Nordlie}
\affiliation{Independent Researcher, Seattle, WA, USA}
\email{nick.nordlie@gmail.com}

\author[orcid=0000-0001-5392-2701]{J.-Y. Zhang}
\affiliation{Department of Physics and Astronomy, The University of Western Ontario, 1151 Richmond St, London, ON N6A 3K7, Canada}
\email{junyan.zhang@uwo.ca}

\begin{abstract}
We searched the first public slitless spectra of the Nancy Grace Roman Space Telescope for ultracool dwarfs. The observations of \NFields{} fields came without extracted spectra, trace models or flux calibration. We calibrated the spectra with field stars and imaging catalogues and classified sources with S/N $\ge10$ in any of three spectral windows. We tested the method in the Euclid Deep Field North, where one programme observed at two roll angles. Light from uncatalogued sources raises the window noise to 2--6 times the photon and read noise. Comparing the two roll angles removes most of the resulting false dwarfs. This programme yields 130 ultracool dwarfs, with estimated purities of 93\%, 77\% and at least 96\% for late-M, L and T dwarfs. We recover injected T dwarfs to 24\,mag in Euclid $J$ (AB). Applied to all \NFields{} fields, the same procedure gives \NSecure{} secure dwarfs, \NSecureNew{} of them new. The grism, 1.6--3.1\,mag shallower than the prism, confirms \NGrismUp{} dwarfs that the prism saw at one roll angle. The \NSecureT{} secure T dwarfs include a new T6 dwarf at about 36\,pc. The \NSecurePrismT{} found with the prism compare with \ExpTShort{} predicted from the local density. We found no Y dwarf in the \VolY{}\,pc$^3$ searched for Y0 dwarfs, where \ExpY{} are expected. At this depth the wide prism tier of Roman's High Latitude Time Domain Survey would classify 45--190 T0--T7 dwarfs but well under one Y dwarf.
\end{abstract}


\section{Introduction}\label{sec:intro}

Slitless spectra at low resolution can classify faint point sources by their broad spectral features, but in a slitless exposure every spectrum overlaps others, and faint galaxies outnumber the point sources of interest. The Nancy Grace Roman Space Telescope will depend on such spectra. Its Wide Field Instrument (WFI) carries a grism for the High Latitude Wide Area Survey and a prism with a resolving power near 100 for the High Latitude Time Domain Survey (HLTDS; \citealt{Spergel2015,Akeson2019,Wang2022,Rose2021,ROTAC2025}). Ultracool dwarfs, of spectral types M7 and later \citep{Kirkpatrick2005}, suit such a prism, because absorption by water and, in T dwarfs, methane divides their near-infrared flux into broad peaks in the $Y$, $J$ and $H$ bands \citep{Cushing2005}. How reliably the prism separates these dwarfs from galaxies, and to what depth, is therefore a practical question for the design and analysis of the Roman surveys.

Ultracool dwarfs at hundreds of parsecs trace the vertical structure of the Galactic disk and the age distribution of brown dwarfs \citep{Ryan2011,CarneroRosell2019,Sorahana2019,Aganze2022a,Aganze2022b}. The nearby censuses cover L, T and Y dwarfs within 20\,pc \citep{BardalezGagliuffi2019,Kirkpatrick2021,Kirkpatrick2024,Best2021}. Most known Y dwarfs lie within this distance \citep{Cushing2011,Kirkpatrick2012,Luhman2014,Leggett2017,Kirkpatrick2024}. In deeper fields, \citet{Cuby1999} discovered a methane dwarf in the NTT Deep Survey, later classified as T7 \citep{Lodieu2009}, and \citet{Liu2002} found a T3--T4 dwarf in the IfA Deep Survey. In Hubble images and grism spectra, M dwarfs at kiloparsec distances trace the scale height of the thin disk \citep{Pirzkal2009,Holwerda2014}, and T dwarfs have been found to about 400\,pc \citep{Masters2012}; JWST spectra and photometry reach brown dwarfs at kiloparsec distances \citep{Langeroodi2023,Burgasser2024,Hainline2024,Morrissey2026}, with Y-dwarf candidates to 1--2\,kpc \citep{Hainline2026}. Euclid has begun to fill the range between with dwarfs selected from its photometry and typed from spectra of its near-infrared spectrometer and photometer, NISP \citep{DominguezTagle2025,DominguezTagle2026,Banados2025,Zerjal2026,Mohandasan2026,Kiwy2026,Zhang2025}. For Roman, the colours of substellar objects have been predicted from known brown dwarfs \citep{BYW2026}, and the numbers of ultracool dwarfs in its Galactic Bulge survey have been forecast \citep{Tamburo2023}. The prism spans 0.76--1.8\um, including the $Y$-band peak below 1.2\um\ that Euclid's red grism misses.

\begin{figure*}
\centering
\includegraphics{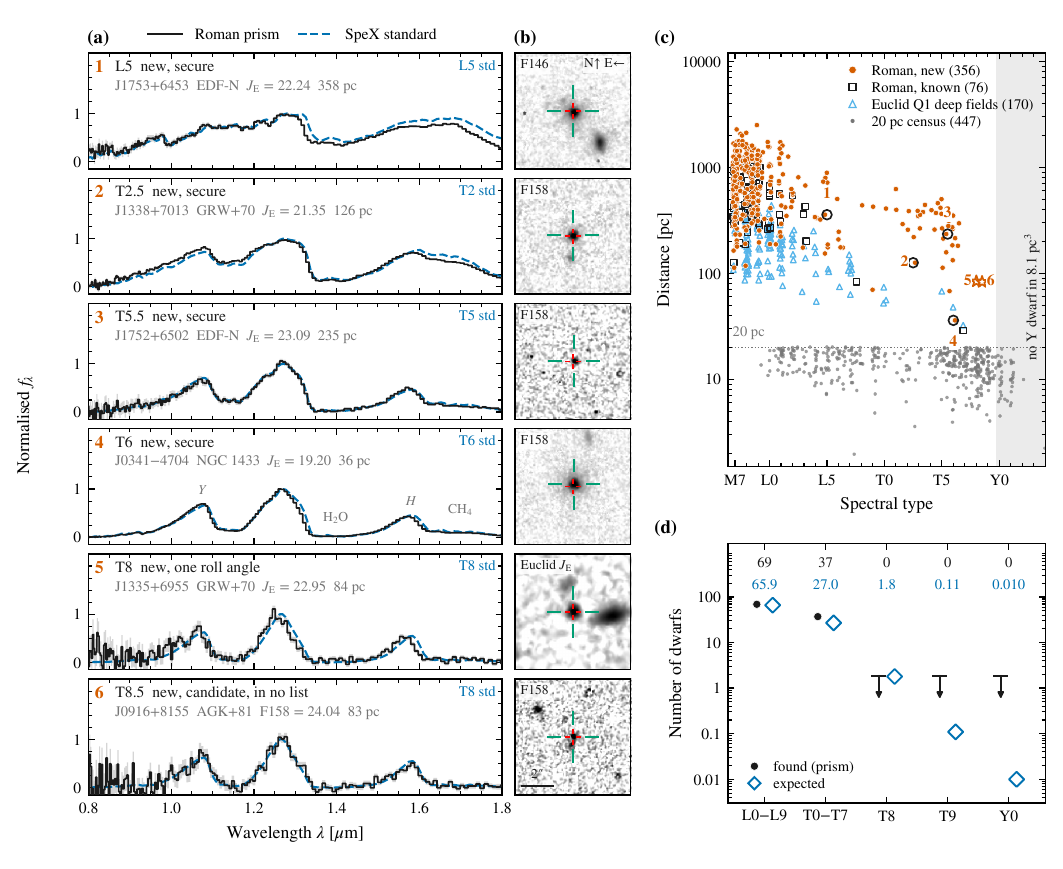}
\caption{New ultracool dwarfs in the Roman slitless spectra. (a) Prism spectra of six dwarfs that we classify for the first time, L5 to T8.5, with $1\sigma$ bands and the SpeX standard of the same or the preceding subtype (blue, dashed), scaled to its peak. Dwarfs 5 and 6 lie outside the secure sample: the T8 dwarf was seen at one roll angle, and the T8.5 candidate fails the morphology test. (b) Images on a common $7.2\arcsec$ grid, north up and east left, from Roman, or from Euclid for dwarf 5; red marks the catalogue position, green the position in the Roman images. (c) Photometric distance against spectral type for the \NSecure{} secure dwarfs of all fields, with the deep-field dwarfs of the Euclid Quick Data Release 1 (Q1) \citep{Mohandasan2026} and the 20\,pc census \citep{Kirkpatrick2021}; types are offset slightly for visibility. (d) Dwarfs found with the prism and expected from the local space density (Table~\ref{tab:volume}).\label{fig:hero}}
\end{figure*}

Roman's commissioning data became public at the Mikulski Archive for Space Telescopes (MAST) on 2026 December 8. They include prism exposures of \NFieldsPrism{} fields and grism exposures of \NFieldsGrism{} fields that can be searched for faint point sources, among them the Euclid Deep Fields North and South (EDF-N and EDF-S), but no extracted spectra and no flux calibration for either disperser. \citet{Meier2026} used images from these data to demonstrate a tool for viewing and sharing large images; here we extract and analyse the prism spectra and ask three questions. Can the prism exposures be calibrated from the sky alone, with the stars that fall in the science exposures and an imaging catalogue, well enough to classify ultracool dwarfs by the shape of their spectra? How deep and how pure is that classification in a field where spectra overlap? And how many L, T and Y dwarfs do the spectra contain, compared with the numbers that the local space density predicts? We answer the first two questions in EDF-N, where one programme took 90 exposures at two roll angles and Euclid provides deep photometry and spectra. We then apply the same procedure to all prism fields, and use the grism, which observed five of them and one further field, both as a survey of its own and as a second spectrograph for the sources that the prism observed at one roll angle; the \NFields{} fields cover \AreaAll{}\,deg$^2$. Figure~\ref{fig:hero} shows six of the new dwarfs and the secure sample of all fields. The quasars at $z>4$ found in the same spectra are presented in a companion paper (R.~Tata et al. 2026, ApJL, submitted).

\section{Data}\label{sec:data}

\subsection{Roman slitless exposures}\label{sec:roman}

The WFI has 18 detectors with pixels of 0.11\arcsec, which together image 0.28\,deg$^2$. Its prism disperses 0.757--1.817\um\ over about 220 pixels \citep{Bray2024,Eegholm2025}, with a dispersion that grows toward the red, so the resolving power for a two-pixel line-spread function falls from about 175 at the blue end to 85 at the red end. The grism spreads 1.00--1.92\um\ over a trace four times as long \citep{Wang2022}; we binned its spectra by four pixels along the dispersion, which with the image profile gives resolving powers of about 200--400. We used the Level~2 images, in which the Roman pipeline has fitted the up-the-ramp samples of each pixel, in detector counts per second. Each telescope exposure gives one detector exposure on each of the 18 detectors. The exposures of a source are those in which its spectrum falls on a detector, and its weight in a subset of them is that subset's share of the inverse-variance weight of the combined spectrum. We call the exposures of a field taken at one position angle of the telescope, or within a few degrees of it, a roll group.

\begin{figure}
\centering
\includegraphics{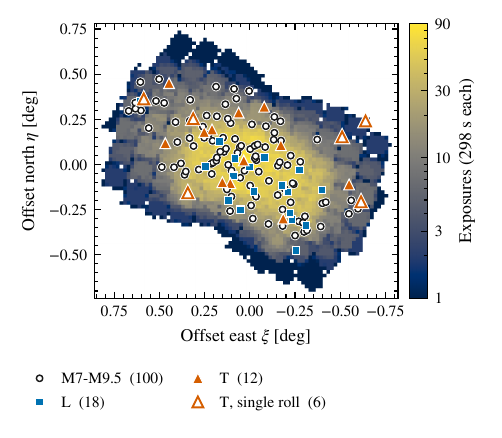}
\caption{Prism coverage of EDF-N and the positions of the ultracool dwarfs of programme 1042. The colour scale shows the number of 298\,s prism exposures of programme 1042 in cells of 1.2\arcmin; offsets are from R.A.\ $=268.0^\circ$, Decl.\ $=+64.76^\circ$, with east to the left. Symbols mark the secure ultracool dwarfs by spectral type and the T dwarfs of the single-roll list.\label{fig:field}}
\end{figure}

Programme 1042 observed EDF-N in October and November with 90 prism exposures (Table~\ref{tab:data}), taken with fine guiding in two roll groups $23^\circ$ apart, the first with one third of the exposures. Successive visits are offset by hundreds of arcseconds, so a source lands on different detectors in different exposures. Figure~\ref{fig:field} shows the coverage; the median point has nine exposures, or 45\,min. We developed the calibration, the noise model and the selection on these exposures, which give the primary sample of Section~\ref{sec:ucd}.

Four other programmes observed EDF-N with the prism (Table~\ref{tab:data}). With them and a few later exposures of programme 1042, the field has 176 exposures. Because nearly all the added exposures belong to the second roll group, the area in which both roll groups contribute is slightly smaller than in programme 1042 alone. We call this set EDF-N, all programmes.

Three more fields have two roll groups. Programme 1062, an early demonstration of the HLTDS observing strategy, observed EDF-S at four position angles, which form two roll groups $10^\circ$ apart; its exposures were released as uncalibrated ramps, which we processed to Level~2 with the Roman pipeline \citep{romancal} and the calibration references of the archive. The PFAC deep field, which takes its name from the target name in the archive, lies near the North Ecliptic Pole and was observed by four programmes, and the field of the white-dwarf standard GRW+70\,5824 by programme 1016, which monitors the flux calibration of the prism.

The remaining fields have one roll group: the field of the standard star AGK+81\,266; the outskirts of the Small Magellanic Cloud (SMC), of which we use 33 of the 162 visits; and nine pointings of programme 1022, which measures stray light with one or two exposures at each of many positions. One of the nine has visits at three position angles, so a small part of it has two roll groups. Programme 1089 observed the field of the galaxy NGC 1433 with prism exposures at two roll angles, released only as ramps; we processed them to Level~2 as for programme 1062, a procedure that reproduces exactly the one Level~2 product of this programme that the archive also provides. In all, the \NFieldsPrism{} prism fields have \NDetExp{} usable detector exposures over \AreaPrism{}\,deg$^2$, of which \AreaTwoRoll{}\,deg$^2$ have two roll groups.

The grism observed six fields (Table~\ref{tab:data}). Five overlap prism fields: EDF-N, the GRW+70 and AGK+81 fields, the PFAC deep field and the SMC outskirts, where the grism took all 162 visits of its programme. The sixth, observed by programme 1061 at R.A.\ $52.6^\circ$, Decl.\ $-52.5^\circ$ in the Euclid wide survey, has no prism exposures; we call it the 1061 field. The grism fields have \NDetExpGrism{} usable detector exposures, and \AreaGrismOut{}\,deg$^2$ of their area lie outside the prism fields.

We left out the prism fields in the Galactic plane and in the Large Magellanic Cloud, where too many spectra overlap for the model of Sect.~\ref{sec:noise}, a programme whose calibration stars saturate, and the in-focus prism exposures of programme 1036, which were taken without guidance and fail the tests of Sect.~\ref{sec:trace}. We did not search the grism exposures of programme 1022 or the three grism exposures of programme 1089.

\begin{deluxetable*}{lcllcrcccll}
\tabletypesize{\scriptsize}
\setlength{\tabcolsep}{1.5pt}
\tablecaption{Roman slitless fields.\label{tab:data}}
\tablehead{\colhead{Field} & \colhead{R.A., Decl.} & \colhead{Disp.} & \colhead{Programmes} & \colhead{Exposures} & \colhead{Detector} & \colhead{Roll} & \colhead{Area} & \colhead{Two rolls} & \colhead{Time (h)} & \colhead{Source list}\\
 & \colhead{(deg)} & & & \colhead{(s)} & \colhead{exposures} & \colhead{groups} & \colhead{(deg$^2$)} & \colhead{(deg$^2$)} & \colhead{med./max.} & }
\startdata
EDF-N, programme 1042 & $(268.01,+64.75)$ & Prism & 1042 & $90\times298$ & 1620 & 2 & 1.29 & 0.68 & 0.75/7.5 & Euclid deep \\
EDF-N, all programmes & $(268.30,+64.96)$ & Prism & 1042, 1015, 1028, 1033, 1034 & 176 (98--602) & 3060 & 2 & 1.91 & 0.62 & 0.83/9.9 & Euclid deep \\
EDF-S & $(58.81,-49.35)$ & Prism & 1062 & $24\times303$ & 431 & 2 & 0.68 & 0.52 & 0.76/1.01 & Euclid deep \\
PFAC deep field & $(264.16,+73.13)$ & Prism & 1084, 1088, 1028, 1033 & 36 (98--699) & 522 & 2 & 0.69 & 0.41 & 1.55/3.4 & Roman \\
GRW+70 field & $(204.70,+70.29)$ & Prism & 1016 & 72 (98, 149) & 1296 & 2 & 1.51 & 0.71 & 0.29/2.5 & Euclid wide \\
AGK+81 field & $(140.71,+81.72)$ & Prism & 1016 & $20\times149$ & 233 & 1 & 0.37 & \nodata & 0.12/0.83 & Roman \\
SMC outskirts & $(13.92,-70.35)$ & Prism & 1017 & $66\times149$ & 930 & 1 & 0.46 & \nodata & 0.83/2.7 & Roman \\
Programme 1022 pointings & \nodata & Prism & 1022 & 35 (98, 149) & 165 & 1--2 & 1.59 & 0.10 & 0.04/0.17 & Roman \\
NGC 1433 field & $(55.54,-47.34)$ & Prism & 1089 & $30\times123$ & 538 & 2 & 0.50 & 0.30 & 0.72/0.72 & Euclid wide \\
\tableline
Prism fields &  &  &  &  & 7175 &  & 7.71 & 2.65 &  & \\
\tableline
EDF-N & $(268.77,+65.27)$ & Grism & 1012, 1033, 1042, 1048 & 104 (98--298) & 1462 & 2 & 1.73 & 0.12 & 0.33/5.4 & Euclid deep \\
GRW+70 field & $(204.70,+70.28)$ & Grism & 1013 & $56\times602$ & 877 & 2 & 1.35 & 0.90 & 0.67/6.2 & Euclid wide \\
AGK+81 field & $(140.84,+81.71)$ & Grism & 1013 & $10\times499$ & 98 & 1 & 0.35 & \nodata & 0.42/0.97 & Roman \\
1061 field & $(52.59,-52.55)$ & Grism & 1061 & $18\times190$ & 295 & 2 & 0.41 & 0.32 & 0.48/0.74 & Euclid wide \\
PFAC deep field & $(264.03,+73.15)$ & Grism & 1033, 1036, 1088 & 51 (98--401) & 663 & 2 & 0.48 & 0.07 & 1.06/1.80 & Roman \\
SMC outskirts & $(13.96,-70.36)$ & Grism & 1014 & $324\times298$ & 3260 & 1 & 0.46 & \nodata & 7.5/7.5 & Roman \\
\tableline
All fields &  &  &  &  & 13830 &  & 8.85\textsuperscript{a} &  &  & \\
\enddata
\tablecomments{The first row is the primary sample; its exposures are part of the second row. ``Prism fields'' sums the \NFieldsPrism{} prism fields below the first row, and ``All fields'' sums both dispersers. Coordinates are the spherical means of the ICRS detector centres, with equal weight per usable detector exposure. The centres of the nine groups of pointings of programme 1022 are $(39.95,-49.36)$, $(69.46,-60.85)$, $(86.23,-49.22)$, $(216.65,+45.30)$, $(228.81,+39.53)$, $(232.55,+57.42)$, $(247.40,+46.90)$, $(255.94,+55.99)$, $(265.31,+56.46)$. Disp.: disperser. Exposures: number $\times$ duration, or number with the durations in parentheses. Detector exposures: those that pass the tests of Sect.~\ref{sec:trace} and overlap the source list. Area: area with at least one exposure. Two rolls: area in which each of two roll groups has at least one fifth of the exposures (the tests of Sect.~\ref{sec:tests} use the share of the weight of each source). Time: exposure time per point, median and maximum. Source list: the catalogue of extraction positions and of the model of overlapping spectra, from the Euclid DR1 deep or wide survey or from Roman F158 images (Sect.~\ref{sec:euclid}). For the prism exposures of the SMC outskirts the row describes the 33 visits used, and for the AGK+81 field the 0.37 of 1.22\,deg$^2$ that the F158 images cover.
\textsuperscript{a}\,Area with at least one exposure of either disperser, counted once where the grism and prism fields overlap.}
\end{deluxetable*}

\subsection{Source lists and comparison spectra}\label{sec:euclid}

Slitless spectra are extracted at known positions, so each field needs a list of targets and a deeper list for the model of overlapping spectra. In EDF-N and EDF-S both come from the merged (MER) catalogue of the Euclid DR1 deep field \citep{Mellier2025,Tereno2026}. We use AB magnitudes for Euclid and Roman photometry. The catalogue lists magnitudes in the visible band $\ie$ of the VIS imager described by \citet{Cropper2025} and in the near-infrared bands $\ye$, $\je$ and $\he$ of NISP, and a point-like probability derived from the morphology of each source. In EDF-N every source within $0.9^\circ$ of the selection centre $(268.03^\circ,+64.78^\circ)$ brighter than 25.5\,mag in $\ye$ or $\je$, or 25.0\,mag in $\he$, is a target. This magnitude cut is the only selection; colours, morphology and published lists were used after classification. The model of overlapping spectra includes all sources brighter than 26.5\,mag in $\ye$, $\je$ or $\he$. The Euclid images precede the Roman exposures by about two years. The GRW+70 field, the NGC 1433 field and the 1061 field lie in the Euclid wide survey, and their lists come from the DR1 catalogue of that survey, observed 1.5--2.5\,yr before the Roman exposures.

The other four fields (the PFAC deep field, the AGK+81 field, the SMC outskirts and the pointings of programme 1022) have no Euclid DR1 data, and their lists are the Roman catalogues from F158 images that the same or neighbouring programmes took within weeks of the slitless exposures. With such a list a nearby dwarf has not moved between the image and the spectrum, the magnitudes and the test of the flux scale are in F158, and the morphology comes from the F158 image. From the prism exposures of all fields we extracted \NExtractedM{} million sources, and from the grism exposures \NExtractedGrismM{} million spectra, most of them of the same sources.

We refer to sources by designations of the form J\textit{hhmmss.ss}$\pm$\textit{ddmmss.s}, from the truncated coordinates of the source list. In the Euclid fields these are the Euclid designations, whose prefix EUCL we omit in the text.

For comparison we used the DR1 combined spectra of the NISP blue grism (0.926--1.366\um) and red grism (1.206--1.892\um; \citealt{Jahnke2025}), which DR1 provides for sources with $\he<23.5$\,mag \citep{Fumana2026}. In flight both grisms have resolving powers of 500--700 for compact sources \citep{Copin2026}, and at the centre of the Roman field the DR1 spectra combine about twice as many red-grism as blue-grism dithers. Controls and comparison samples come from Gaia DR3 \citep{Gaia2016,Gaia2023}, the DESI first data release \citep{DESI2016,DESI2022,DESI2026}, CatWISE2020 \citep{Marocco2021}, SIMBAD \citep{Wenger2000} and the ninth data release of the DESI Legacy Imaging Surveys \citep{Dey2019}. Published ultracool dwarfs in the fields come from \citet{DominguezTagle2025}, \citet{Zerjal2026}, \citet{Mohandasan2026}, \citet{Kiwy2026}, \citet{Zhang2024} and \citet{Tata2026}.

\section{Calibration from field stars}\label{sec:cal}

The public data are detector images with an astrometric solution but without a spectral trace model, wavelength solution or flux calibration for either disperser. We therefore derived all three from the science exposures themselves: the trace and the wavelength zero point from the spectra of stars in each field with known positions and types, and the flux scale from Gaia stars of known colour whose Euclid photometry fixes their brightness. The pre-launch dispersion curve and effective area of the prism served as starting values for these fits.

\subsection{Trace, positions and wavelength scale}\label{sec:trace}

The position of a spectrum on a detector follows from the undispersed position of its source through a trace model, which we fitted in each field on its own point sources. For each detector the model has three smooth functions of detector position, describing the position of the red end of the spectrum relative to the source, the stretch of the dispersion and the tilt, plus one shift per exposure that absorbs pointing and world-coordinate errors. For stars held out of the fit the median registration error in programme 1042 is 0.13 pixel across the dispersion and 0.27 pixel along it, on every detector. The other fields are similar (Table~\ref{tab:fieldcal}), except across the dispersion in the pointings of programme 1022, whose detectors have few stars, and along it in EDF-S. Even the largest of these errors moves a feature by less than the shift of up to two pixels that each template fit allows (Sect.~\ref{sec:class}).
The cross-dispersion profile, which we measured on each detector in EDF-N and used in every field to weight the extraction (Sect.~\ref{sec:noise}), has a full width at half maximum of 1.4--1.7 pixels, so the registration error across the dispersion is under a tenth of the profile width.

The trace model fixes the wavelength scale up to a zero point, which we measured spectroscopically in EDF-N. Fits of spectral templates to several hundred M dwarfs selected from Gaia DR3 put the zero point 0.5 pixel redward of the pre-launch dispersion solution in the median, and individual detectors differ from this median by up to 0.7 pixel. We adopted the zero point of each detector, in EDF-N and in every other field.

Programme 1042 was observed with fine guidance, but four of the added programmes were not: 1062 in EDF-S, 1033 and 1034 in EDF-N, and 1088 in the PFAC deep field. Programme 1022 tracked without guide stars. The astrometry of such an exposure can be wrong by up to 2.5\arcsec, which is more than the shift of the trace model absorbs, so we first measured the offset of each exposure on the traces of its brightest Gaia stars. We then kept an exposure only if its stellar traces are at most 1.2 times as wide as those of guided exposures on the same detector. Every exposure of programme 1062 passes, whereas this rule removes most exposures of programme 1088 and all exposures of nine pointings of programme 1022. The in-focus prism exposures of programme 1036, also taken without guidance, have too few stars to measure the offsets and stellar traces wider than this limit, so we did not use them.

\subsection{Flux scale}\label{sec:flux}

\begin{figure*}
\centering
\includegraphics{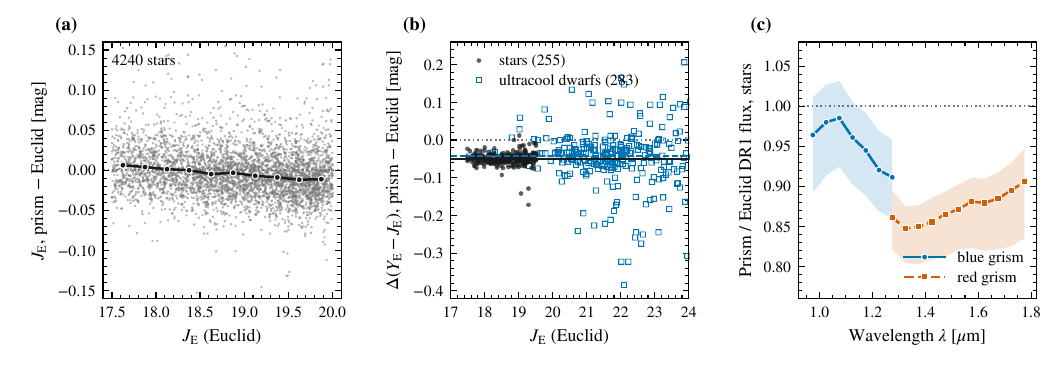}
\caption{Flux calibration of the prism against Euclid. (a) Synthetic $\je$ from the prism spectrum minus the Euclid $\je$ for the 4240 isolated stars that set the flux scale, with running medians (circles). (b) Synthetic minus Euclid $\ye-\je$ colour for 255 bright stars (filled circles) and 283 ultracool dwarfs (open squares), with their medians (solid and dashed lines). (c) Ratio of the prism flux to the Euclid DR1 blue-grism (circles, solid line) and red-grism (squares, dash-dotted line) flux for the 255 stars, in windows of 50\,nm; the shading spans the 16th to 84th percentiles.\label{fig:cal}}
\end{figure*}

The response of the prism is the pre-launch effective area multiplied by a smooth correction between 0.88 and 1.00, which we derived in EDF-N from Gaia DR3 stars of $G=15$--19\,mag by comparing their spectra with stellar templates chosen by Gaia colour and scaled to their Euclid $\je$. The same comparison converts detector counts per second to flux density, and we used this response in every field. The scale is therefore tied to $\je$, and the median synthetic $\je$ of isolated stars with $17.5<\je<20$ equals the Euclid value by construction (Fig.~\ref{fig:cal}a). What these bright stars test is the uniformity of the scale: their scatter is 0.026\,mag, and the median changes by less than 0.02\,mag with magnitude and between areas of the sky, so one response serves all detectors. For faint sources the noise of Section~\ref{sec:noise} dominates the flux uncertainty.

The three other prism fields with Euclid photometry test this scale away from the exposures that defined it (Table~\ref{tab:fieldcal}). In the GRW+70 and NGC 1433 fields the median synthetic $\je$ of isolated stars agrees with the Euclid value within 0.04\,mag, whereas in EDF-S it is 0.09\,mag fainter. The EDF-S exposures were taken without fine guidance, although their traces are as narrow as guided ones, and the origin of their offset is unknown; if it lies in the prism scale, the EDF-S volumes of Section~\ref{sec:ydwarfs} are 13\% too large. Where the source list is a Roman F158 catalogue, the same stars give the offset of the catalogue from the prism scale, which we removed from the catalogue magnitudes; there the scatter, 0.06--0.12\,mag, is the test.

Synthetic $\ye-\je$ colours test the shape of the response: from the prism they are bluer than the Euclid colours by 0.050\,mag for bright stars and 0.042\,mag for ultracool dwarfs, at all magnitudes (Fig.~\ref{fig:cal}b), so the prism's flux in the $Y$ band relative to $J$ is about 4.7\% higher than the Euclid photometry implies. Because stars and dwarfs share the offset although their spectra differ greatly below 1.2\um, we attribute it to the response. We left it uncorrected, because it shifts the types of faint dwarfs by much less than their uncertainties.

The Euclid DR1 spectra of the same stars and dwarfs compare the prism with an independent spectrograph (Appendix~\ref{app:bgs}). For bright stars the prism's $Y/J$ flux ratio exceeds that of the blue grism by the sum of the offsets of the two instruments from the Euclid photometry. Toward fainter magnitudes the DR1 blue- and red-grism spectra gain additive terms of about 3.5 and 5\,$\mu$Jy, means of offsets that scatter by about 5\,$\mu$Jy from spectrum to spectrum, which dominate the DR1 spectra of dwarfs fainter than $\je\approx22$\,mag. Over their common wavelength range the prism therefore gives the more reliable spectra of the faint dwarfs of this paper, and we compare types with DR1 only where these terms are small.

\subsection{The grism}\label{sec:grismcal}

We calibrated the grism in the same way, from stars alone (Table~\ref{tab:grismcal}). A first calibration from the guided exposures of programme 1012 in EDF-N was carried to the other fields, where the shifts of each exposure, the trace surfaces, the sky frames and the flux zero point were fitted again on the field's own stars. After rejection of $5\sigma$ outliers, held-out stars scatter about the fitted traces by at most 0.10 pixel across the dispersion and 0.15 binned pixel along it. A detector whose held-out stars scatter by more than 0.5 pixel across the dispersion or one binned pixel along it was left out; five detectors fail in the SMC outskirts, where every position is also covered by other detectors, and one in the PFAC deep field, whose exposures we left out of the extraction there.

The wavelength zero point, set by the edges of the grism band in stellar spectra, agrees within 2.0\,nm with the emission lines of galaxies and quasars with DESI redshifts in EDF-N, and within 3.2\,nm with stellar absorption features in the other fields, against a bin width of 4\,nm. Where Euclid photometry exists the flux scale is tied to $\je$ with a scatter of 0.04--0.06\,mag, and the synthetic $\he$ of stars held out of the fit agrees with the Euclid value within 0.03\,mag. Where the scale is tied to F158, the residuals of bright stars step by up to 0.25\,mag, with opposite signs in different fields, which raises their scatter (Table~\ref{tab:grismcal}). Because an error of the grism extraction would have the same sign in every field, we attribute the steps to the photometry of bright stars in the Roman catalogues; they are small against the 0.5\,mag that the flux test allows (Sect.~\ref{sec:tests}).

\begin{deluxetable*}{lcccccccrccc}
\tabletypesize{\footnotesize}
\setlength{\tabcolsep}{3pt}
\tablecaption{Calibration, noise and depth of the grism fields.\label{tab:grismcal}}
\tablehead{\colhead{Field} & \multicolumn{2}{c}{Registration} & \colhead{$\lambda$ offset} & \multicolumn{2}{c}{Flux scale} & \multicolumn{2}{c}{Flux test ($\je$ fields)} & \colhead{Stars} & \colhead{$k_\mathrm{w}$} & \colhead{$J_{50}$(T5)} & \colhead{Bright-end}\\
 & \colhead{across} & \colhead{along} & \colhead{(nm)} & \colhead{band} & \colhead{scatter} & \colhead{median} & \colhead{scatter} & & & & \colhead{fraction}}
\startdata
EDF-N & 0.06 & 0.12 & 2.0 & $\je$ & 0.04 & $+0.00$ & 0.05 & 1117 & 5.2--22.7 & 20.8--21.3 & 0.38--0.82 \\
GRW+70 field & 0.05 & 0.10 & 0.1 & $\je$ & 0.04 & $+0.03$ & 0.05 & 560 & 4.7--20.1 & 21.5--22.2 & 0.72--0.84 \\
AGK+81 field & 0.05 & 0.13 & 0.3 & F158 & 0.13 & \nodata & \nodata & 505 & 9.5--13.1 & 20.9--21.2 & 0.60--0.89 \\
1061 field & 0.06 & 0.15 & 0.7 & $\je$ & 0.06 & $+0.03$ & 0.07 & 156 & 5.2--12.0 & 21.1--21.2 & 0.67--0.80 \\
PFAC deep field & 0.10 & 0.15 & 0.1 & F158 & 0.17 & \nodata & \nodata & 799 & 8.1--14.5 & 20.9--21.7 & 0.65--0.82 \\
SMC outskirts & 0.07 & 0.09 & 3.2 & F158 & 0.21 & \nodata & \nodata & 1373 & 7.8--58.3 & 20.8--21.1 & 0.21--0.61 \\
\enddata
\tablecomments{Registration: robust scatter of held-out stars about the fitted trace after $5\sigma$ rejection, across the dispersion in pixels and along it in bins of four pixels. $\lambda$ offset: median offset of the wavelength scale from DESI emission lines (EDF-N) or stellar features (other fields). Flux scale: band to which the scale is tied, and the robust scatter of isolated stars in magnitudes. Flux test: median and scatter of the synthetic minus the Euclid $\he$ of held-out stars. $k_\mathrm{w}$: range of the noise scale of the spectral windows over the numbers of exposures. $J_{50}$(T5): range over the bins of exposure number of the $\je$ at which half of the unshifted injected T5 dwarfs that are classified at $\je\le22$\,mag are still classified as ultracool dwarfs. Bright-end fraction: range of the fraction of injected T5 dwarfs classified as ultracool dwarfs at $\je\le22$\,mag.}
\end{deluxetable*}

\section{Extraction, noise and classification}\label{sec:extract}

\subsection{Extraction and the confusion noise}\label{sec:noise}

For every target and exposure we subtracted a sky frame and a model of all other catalogued spectra, as in slitless surveys with the Hubble Space Telescope \citep{Kummel2009,Atek2010,Brammer2012,Momcheva2016}, weighted the pixels across the dispersion by the measured profile \citep{Horne1986}, and combined the exposures on a common wavelength grid with inverse-variance weights and $5\sigma$ clipping. The sky frame of each detector is the median of all its exposures with sources rejected, scaled to each exposure. In the model of the scene each neighbour first has a smooth spectrum through its catalogue fluxes ($\ie$, $\ye$, $\je$ and $\he$ in the Euclid fields), which a second iteration replaces by its own extracted spectrum where that spectrum has S/N $\ge20$ and a synthetic magnitude within 0.5\,mag of the catalogue value, so bright neighbours are subtracted with their real spectral shapes. Pixels where the subtracted light exceeds 30\% of the target's own model or $3\sigma$ are masked. Besides the combined spectrum we kept separate combinations for the two roll groups and for two halves of the exposures, the odd- and even-numbered ones; because successive visits are offset, the two halves observe a position on different detectors.

\begin{figure*}
\centering
\includegraphics{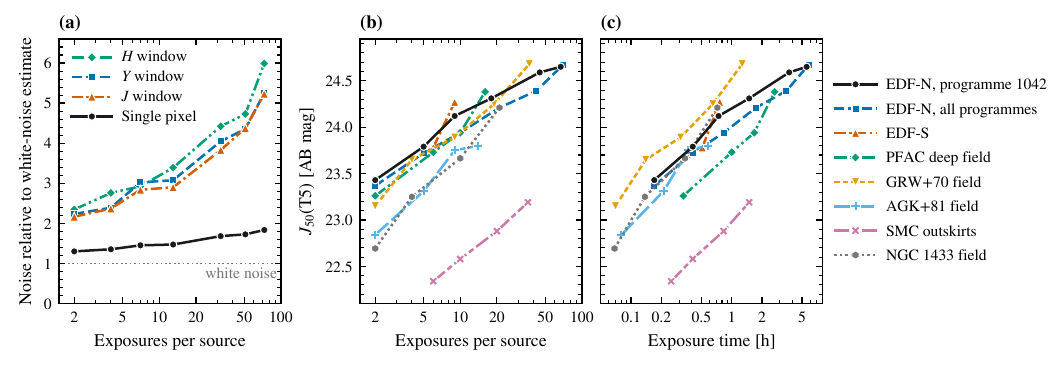}
\caption{Noise and depth of the prism spectra. (a) Noise scale $k$ at the 4500 blank positions of programme 1042, the robust scatter of their flux divided by the formal error from photon and read noise, against the number of exposures, for a single pixel and for the flux summed over the $Y$, $J$ and $H$ windows of Section~\ref{sec:noise}. (b) $J_{50}$ of injected T5 dwarfs in each prism field against the median number of exposures in the bins of Table~\ref{tab:fieldcal}; the programme 1022 pointings are omitted. (c) The same against exposure time, the number of exposures times the median exposure length of the field.\label{fig:noise}}
\end{figure*}

The noise of these spectra exceeds the photon and read noise. We measured it in each field at blank positions, more than 3\arcsec\ from any catalogued source, extracted in the same way; programme 1042 has 4500. For each field and number of exposures we define the noise scale $k$ as the robust scatter (the normalized median absolute deviation) of the blank-position values divided by their formal errors, for single pixels ($k_\mathrm{pix}$) and for the flux summed over each of three windows centred on the $Y$, $J$ and $H$ peaks of a T dwarf ($k_\mathrm{w}$; the window limits are in Table~\ref{tab:noise}). In programme 1042 the window noise is 2.2--6.0 times the formal error and rises with the number of exposures (Fig.~\ref{fig:noise}a). We define the S/N of a window as its summed flux divided by $k_\mathrm{w}$ times its formal error, for windows at least 60\% unmasked, and $\snw$ of a source as the largest of its three window values. This ratio is scaled to the core of the blank-sky distribution, whose tails are far longer than Gaussian: in programme 1042, 7.3\% of the blank positions have $\snw\ge10$ in at least one window. We therefore measured false-positive rates at the blank positions themselves instead of reading $\snw$ as a Gaussian significance.

The blank-sky noise of programme 1042 has three properties that point to faint uncatalogued sources. It is fixed on the sky: the $J$-window S/N values of the two halves of the exposures are strongly correlated, although the halves observe a position on different detectors, which excludes detector effects. It changes with the dispersion direction, because the correlation between the two roll groups is much weaker (Table~\ref{tab:noise}). And its tail does not come from errors in the subtraction of catalogued neighbours: the blank positions with the least subtracted light reach $\snw\ge10$ as often as those with the most, although subtraction errors widen the core of the distribution. A prism trace is 24\arcsec\ long and overlaps on average one uncatalogued source of magnitude 26--27. Because the light of such a source is correlated along the spectrum, it adds noise on the scale of a spectral window, which averaging over exposures at the same roll angle does little to reduce, while the other roll angle moves the overlapping trace to another part of the spectrum.

This confusion noise makes the depth grow slowly with exposure time (Fig.~\ref{fig:noise}b). In programme 1042 the magnitude at which the median point source reaches the threshold in the $J$ window becomes fainter by only 1.0\,mag between the shallowest and the deepest parts of the field, little more than half of what white noise would give (Table~\ref{tab:noise}). We measure the depth of the classification as $J_{50}$, the magnitude at which the fraction of injected dwarfs classified as ultracool dwarfs, before the tests of Sect.~\ref{sec:tests}, falls to half its value for bright dwarfs (Sect.~\ref{sec:inj}). It grows in the same way, and for T5 dwarfs it hardly changes over the deepest part of the field, where it reaches $\je\approx24.6$\,mag (Table~\ref{tab:noise}).

Across fields, $J_{50}$ follows the number of exposures (Table~\ref{tab:fieldcal}; Fig.~\ref{fig:noise}b, c).\label{sec:f1017} At a given number of exposures the four fields with two roll groups besides the NGC 1433 field have the same $J_{50}$ for T5 dwarfs within 0.4\,mag, although their exposure lengths differ sevenfold, and the NGC 1433 field, shallower with few exposures, catches up with them where it has many. A fit over these fields gives a gain of $0.97\pm0.08$\,mag per decade in the number of exposures but none in their length, where background-limited spectra would gain 1.25\,mag in either. The fields with the longest and shortest exposures, however, also have the deepest and shallowest source lists, and once the fit allows for the kind of list the gain with exposure length is unconstrained (Table~\ref{tab:noise}). Within EDF-N, where the list is fixed, shorter exposures lose half the depth that background-limited spectra would lose. We conclude that the depth grows much more slowly than for background-limited spectra, and that these data cannot separate the effect of exposure length from that of the source list.

The fields with one roll group are shallower. In the AGK+81 field $J_{50}$ is a few tenths of a magnitude brighter than in those four fields at the same number of exposures, for a reason we have not identified. In the SMC outskirts it is 1.4\,mag brighter, because the source list comes from short F158 images of a field crowded with stars of the SMC, so more of the overlapping sources are missing from the model of the scene.

Confusion limits the grism even more, because its spectra are four times longer and overlap more neighbours: its window noise is higher still (Table~\ref{tab:grismcal}). At the same number of exposures it therefore reaches 1.6--3.1\,mag less deep than the prism, and it also classifies fewer of the bright injected dwarfs (Table~\ref{tab:noise}). The volumes of Section~\ref{sec:ydwarfs} include both effects.

\begin{deluxetable*}{lcc}
\tabletypesize{\footnotesize}
\tablecaption{Noise and depth of the slitless spectra.\label{tab:noise}}
\tablehead{\colhead{Quantity} & \colhead{Measured} & \colhead{White noise}}
\startdata
\multicolumn{3}{l}{\textit{Programme 1042, blank positions}} \\
Windows $Y$, $J$, $H$ (\um) & 0.98--1.12, 1.17--1.34, 1.48--1.70 & \\
$k_\mathrm{pix}$; $k_\mathrm{w}$ & 1.3--1.8; 2.2--6.0 & 1; 1 \\
Blank positions at $\snw\ge10$ & 7.3\% (327 of 4500) & \\
Rank correlation, two halves; two roll groups & 0.54--0.84; 0.25 & 0; 0 \\
At $\snw\ge10$: least; most subtracted light\textsuperscript{a} & 8--9\%; 6--7\% & \\
\multicolumn{3}{l}{\textit{Programme 1042, depth}} \\
Gain of $\je$ at $\snw=10$, 2 to 45 exposures & 1.0\,mag & 1.7\,mag \\
$J_{50}$ (T5), 2 to 67 exposures & 23.43 to 24.65 & \\
Gain of $J_{50}$ (T5), 2 to 67; beyond 45 exposures & 1.2; $<0.1$\,mag & 1.9\,mag \\
\multicolumn{3}{l}{\textit{Prism fields with two roll groups}\textsuperscript{b}} \\
Gain of $J_{50}$ per decade in number of exposures & $0.97\pm0.08$\,mag & 1.25\,mag \\
Gain per decade in exposure length & $0.00\pm0.15$\,mag & 1.25\,mag \\
\quad with an offset for each kind of source list & $0.6\pm0.6$\,mag & 1.25\,mag \\
EDF-N, 200\,s against 298\,s exposures & $0.10\pm0.02$\,mag shallower & 0.2\,mag \\
NGC 1433 field against the others & 0.4--0.7\,mag shallower, 1--6 exposures & \\
\multicolumn{3}{l}{\textit{Fields with one roll group}} \\
AGK+81 field, $J_{50}$ & 0.2--0.5\,mag brighter & \\
SMC outskirts, $J_{50}$; $k_\mathrm{w}$ & 1.4\,mag brighter; 5--10 & \\
\multicolumn{3}{l}{\textit{Grism}} \\
$J_{50}$ (T5) & 20.8--22.2 & \\
Injected T5 dwarfs at $\je\le22$\,mag classified & 38--89\% (SMC 21--61\%) & \\
\quad the same for the prism & 95--100\% & \\
\enddata
\tablecomments{White noise: the value expected for uncorrelated photon and read noise, or for background-limited spectra in the gains. Rank correlation: Spearman coefficient of the $J$-window S/N values of the two halves of the exposures (range over depth) or of the two roll groups. Gains of $J_{50}$ across fields: fit over the 17 bins of Table~\ref{tab:fieldcal} in the four fields with two roll groups other than the NGC 1433 field. Comparisons for one-roll fields are with the median of those four fields at the same number of exposures. The SMC source list comes from 66\,s F158 images.
\textsuperscript{a}\,Quarter of blank positions with the least and with the most light subtracted from neighbours; subtraction errors widen the core of the distribution by about 60\%.
\textsuperscript{b}\,The NGC 1433 field reaches the others at 13--30 exposures.}
\end{deluxetable*}

\begin{deluxetable*}{lccccrccccccc}
\tabletypesize{\footnotesize}
\setlength{\tabcolsep}{3pt}
\tablecaption{Registration, flux scale, noise and depth in each prism field.\label{tab:fieldcal}}
\tablehead{\colhead{Field} & \multicolumn{2}{c}{Registration (pixel)} & \multicolumn{3}{c}{Flux scale} & \colhead{$k_\mathrm{w}$} & \multicolumn{6}{c}{$J_{50}$ of T5 dwarfs, by number of exposures}\\
 & \colhead{across} & \colhead{along} & \colhead{median} & \colhead{scatter} & \colhead{stars} & & \colhead{1--2} & \colhead{3--6} & \colhead{7--12} & \colhead{13--30} & \colhead{31--60} & \colhead{$>60$}}
\startdata
EDF-N, programme 1042 & 0.13 & 0.27 & \phs0.00\textsuperscript{a} & 0.03 & 4240 & 2.2--6.0 & 23.4 & 23.8 & 24.1 & 24.3 & 24.6 & 24.7 \\
EDF-N, all programmes & 0.12 & 0.30 & $+0.00$ & 0.03 & 6842 & 1.8--5.6 & 23.4 & 23.7 & 23.9 & 24.2 & 24.4 & 24.7 \\
EDF-S & 0.11 & 0.87 & $+0.09$ & 0.03 & 1346 & 2.6--3.3 & \nodata & 23.8 & 24.3 & \nodata & \nodata & \nodata \\
PFAC deep field & 0.11 & 0.15 & $-0.19$\textsuperscript{b} & 0.12 & 2506 & 2.9--5.5 & 23.3 & 23.7 & 23.9 & 24.4 & \nodata & \nodata \\
GRW+70 field & 0.16 & 0.54 & $-0.04$ & 0.04 & 2164 & 1.4--2.8 & 23.2 & 23.7 & 23.9 & 24.3 & 24.7 & \nodata \\
AGK+81 field & 0.14 & 0.56 & $-0.19$\textsuperscript{b} & 0.06 & 1142 & 2.4--3.4 & 22.8 & 23.3 & 23.8 & 23.8 & \nodata & \nodata \\
SMC outskirts & 0.10 & 0.20 & $+0.02$\textsuperscript{b} & 0.11 & 4293 & 4.8--10.2 & \nodata & 22.3 & 22.6 & 22.9 & 23.2 & \nodata \\
Programme 1022 pointings & 0.06--0.39\textsuperscript{c} & 0.15--0.32 & $-0.22$\textsuperscript{b} & 0.10 & 190 & 1.4--1.9 & 22.3--23.2 & 23.0 & \nodata & \nodata & \nodata & \nodata \\
NGC 1433 field & 0.18 & 0.32 & $-0.01$ & 0.06 & 978 & 1.9--2.7 & 22.7 & 23.2 & 23.7 & 24.2 & \nodata & \nodata \\
\enddata
\tablecomments{Registration: median distance of held-out stars from the fitted trace, across and along the dispersion. Flux scale: median and robust scatter, in magnitudes, of the synthetic minus the catalogue magnitude of isolated stars ($\je$ in the Euclid fields, F158 elsewhere). $k_\mathrm{w}$: range of the noise scale of the spectral windows over the numbers of exposures; it is lowest in the GRW+70 field and the programme 1022 pointings, whose short exposures have large formal errors. $J_{50}$: the $\je$ at which the fraction of unshifted injected T5 dwarfs classified as ultracool dwarfs, before the tests of Sect.~\ref{sec:tests}, falls to half of its median at $\je\le22$\,mag; bins under 0.01\,deg$^2$ are omitted.
\textsuperscript{a}\,Zero by construction, because these stars set the flux scale.
\textsuperscript{b}\,Offset of the Roman F158 catalogue from the prism scale, which we removed from the catalogue magnitudes.
\textsuperscript{c}\,Range over six pointings. On 12 detectors of three one-exposure pointings, which have only 12--17 stars each for the trace fit, the test with held-out stars fails; the fluxes of the 454 stars extracted there scatter about the catalogue values by 0.22\,mag, against 0.18\,mag on the other detectors. One pointing reaches only $J_{50}=21.6$ and is not included in the range.}
\end{deluxetable*}

\subsection{Classification}\label{sec:class}

We classified every source with $\snw\ge10$ in the $Y$, $J$ or $H$ window, \NClassified{} in all fields, fitting each spectrum over 0.80--1.80\um\ with each template of a library of observed and model ultracool dwarfs, stars of all types including giants, galaxies and quasars (Table~\ref{tab:library}), converted to counts per pixel with the measured response and dispersion. Each fit has three free parameters: a positive amplitude, a wavelength shift of up to two pixels, and a constant pedestal with a Gaussian prior whose width is the scatter of the mean level of blank spectra. The $\chi^2$ is diagonal and omits masked pixels; the error of each pixel is its formal error times $k_\mathrm{pix}$, with 3\% of the smoothed flux added in quadrature. Because the noise is correlated along the spectrum, $\chi^2$ differences overstate the significance of a preference, and we measured with controls the contamination that our threshold lets through (Sect.~\ref{sec:purity}).

A source is classified as an ultracool dwarf when its best dwarf template is of type M7 or later and beats both the best template of the other families and the best M0--M5 template by $\Delta\chi^2\ge25$. We classified the grism spectra in the same way over 1.00--1.92\um, with the templates integrated over the binned grism pixels. The spectral type is the minimum of the $\chi^2$ envelope over type. Its uncertainty is the larger of the $\Delta\chi^2=1$ half-width and the scatter of injected dwarfs of the same class and $\snw$ (Sect.~\ref{sec:inj}). For injected late-M dwarfs, and for T dwarfs with $\snw\ge20$, this scatter is half a subtype (68\% range). It grows to one subtype for fainter T dwarfs, Y dwarfs and the brighter L dwarfs, and to 1.5 subtypes for fainter L dwarfs, whose smooth spectra carry the least type information; Y dwarfs are typed one subtype early in the median. A pair of strong emission lines can resemble the $J$ and $H$ peaks of a T dwarf, so for sources whose single-template fits favour a dwarf by $\Delta\chi^2\ge9$ we also fitted non-negative combinations of galaxy templates with free emission lines on a fine redshift grid.

Three properties of the library could bias these classifications, so we tested each in programme 1042 by refitting the 59,248 sources whose best dwarf or star template is of type M7 or later, among them 129 of the 130 secure dwarfs (Table~\ref{tab:library}). First, the library holds six galaxy templates for every dwarf template, and because a source takes the class of its best template, the larger family fits noise better by chance. Reducing the galaxies at random to the number of dwarf templates adds 105--159 ultracool dwarfs to the 1129 and removes none, so the imbalance makes the classification more conservative, and the purity of Section~\ref{sec:purity} was measured with it. A prior that gives each family equal weight removes 54 dwarfs that lie close to the threshold; eight of them are secure dwarfs. Second, the earlier-type stars and giants decide many cases: without them 339 more sources would be classified as ultracool dwarfs, and for 67 of the 78 T dwarfs of Tables~\ref{tab:tdwarfs} and \ref{tab:tdwarfs2} the best template of the other families is a late-M giant, whose water bands resemble those of a dwarf (Fig.~\ref{fig:tdwarfs}).

Third, the fits ignore foreground extinction. Toward the dwarfs of every field the dust model of \citet{Planck2016} and the map of \citet{Schlegel1998}, recalibrated by \citet{Schlafly2011}, give $E(B-V)\le0.065$, or $A_V\le0.20$ for the extinction law of \citet{Cardelli1989}, which reddens a spectrum by at most 0.09\,mag between 0.8 and 1.8\um. Dereddening the spectra of programme 1042 by the column toward EDF-N changes no T dwarf and moves three L dwarfs by one subtype, but 15 of the 99 secure late-M dwarfs refitted, all typed M7, then fit M6 templates better and leave the sample. Extinction at this level therefore makes the number of late-M dwarfs uncertain by about 15\%, while it leaves the membership of the L and T samples unchanged.

\newcommand{\librarycell}[1]{\parbox[t]{10.2cm}{\raggedright #1\strut}}
\begin{deluxetable*}{llr}
\tabletypesize{\footnotesize}
\tablecaption{Template library and the tests of its composition in programme 1042.\label{tab:library}}
\tablehead{\colhead{Family or test} & \colhead{Content or change} & \colhead{Templates or sources}}
\startdata
Ultracool dwarfs & \librarycell{SpeX prism spectra M7--T9 \citep{Burgasser2014}} & 3211 \\
 & \librarycell{HST and JWST Y dwarfs \citep{Schneider2015,Manjavacas2019,Beiler2024}} & \\
 & \librarycell{Sonora, LOWZ and ATMO models to 250\,K \citep{Marley2021,Mukherjee2024,Morley2024}} & \\
 & \librarycell{\citep{Mang2026,Meisner2021,Phillips2020}} & \\
Stars & \librarycell{SpeX M0--M6 dwarfs} & 239 \\
 & \librarycell{dwarfs and subgiants, O to M \citep{Pickles1998,Rayner2009}; SpeX} & 119 \\
 & \librarycell{giants and supergiants, O to late M, Mira variables among them} & 253 \\
Galaxies & \librarycell{EAZY sets \citep{Brammer2008}; observed atlas \citep{Brown2014}} & 18,576 \\
 & \librarycell{young blue templates \citep{Larson2023}; intergalactic absorption \citep{Madau1995}} & \\
Quasars & \librarycell{composite spectra to $z=7.5$ \citep{Selsing2016,Glikman2006}} & 110 \\
All & & 22,508 \\
\tableline
Fewer galaxies\textsuperscript{a} & \librarycell{ultracool dwarfs added; removed} & 105--159; 0 \\
Equal family weights\textsuperscript{b} & \librarycell{dwarfs removed, all within $\Delta\chi^2=6.5$ of the threshold; secure} & 54; 8 \\
No earlier-type stars or giants & \librarycell{ultracool dwarfs added} & 339 \\
Dereddened by $A_V=0.10$ & \librarycell{secure late-M dwarfs lost (all M7); L dwarfs retyped; T changed} & 15 of 99; 3; 0 \\
\enddata
\tablecomments{Tests: refits of the 59,248 sources of programme 1042 whose best dwarf or star template is of type M7 or later, against 1129 sources classified as ultracool dwarfs with the full library. The refit includes 129 of the 130 secure dwarfs, 99 of them late-M; the one extracted at a displaced position was not refitted.
\textsuperscript{a}\,Galaxy templates reduced at random to 3211, the number of dwarf templates; ten draws.
\textsuperscript{b}\,A term $2\ln N$ added to the $\chi^2$ of a family of $N$ templates.}
\end{deluxetable*}

\subsection{Tests after classification}\label{sec:tests}

At faint magnitudes the classification alone is impure: in programme 1042 most of the faint sources among the 1129 classified as ultracool dwarfs are galaxies whose spectra are distorted by an overlapping trace (Sect.~\ref{sec:sample}). Three tests distinguish these from dwarfs. The flux test requires the magnitude synthesized from the spectrum to match the catalogue magnitude in the same band ($\je$ in the Euclid fields, F158 elsewhere) within 0.5\,mag, so that the extracted light is that of the catalogued source. The roll test uses the fact that an overlapping trace falls on a different part of the spectrum at each roll angle while the target stays in place. Where both roll groups contribute at least 20\% of the weight, we refitted the spectrum of each roll group with the dwarf template and the best star, galaxy and quasar templates of the combined fit; each roll group must prefer the dwarf by $\Delta\chi^2\ge2$, and the two dwarf amplitudes $a_1$ and $a_2$, with fractional errors $\sigma_1$ and $\sigma_2$, must satisfy
\begin{equation}
\left|\ln(a_2/a_1)\right|\le4\,\left(\sigma_1^2+\sigma_2^2+s^2\right)^{1/2},\label{eq:roll}
\end{equation}
with $s=0.10$. The term $s$ allows for calibration differences between the roll groups, which we measured on the classified point sources of programme 1042 that pass the flux test at two roll angles: the amplitude ratio scatters beyond its formal errors by an amount that falls with S/N, from 13\% in quadrature for faint sources (Table~\ref{tab:sterm}). In EDF-S the roll groups are only $10^\circ$ apart, so there the test separates an overlapping trace from the target only when the neighbour lies more than about 1.3\arcsec\ away. The morphology test sets aside sources that the source list marks as extended: in the Euclid fields, those with a point-like probability below 0.1, and elsewhere those that the F158 catalogue flags as extended.

Sources that pass all three tests form the secure sample. Those that pass the first two and are resolved by Euclid are the resolved candidates, and point-like sources that pass the flux test but have only one roll group with at least 20\% of the weight form the single-roll list. We also searched for spectra displaced from their catalogue positions, because a nearby dwarf moves by several pixels in the two years between the Euclid and Roman epochs; matched filters on stacks offset by up to 2.75\arcsec\ found candidates that we re-extracted at the displaced position. Where the source list is a Roman catalogue from the weeks of the prism exposures, the catalogue positions are already those of the Roman epoch.

Where a source has spectra from both dispersers, the two take the place of the two roll groups, because an overlapping trace falls on different parts of the two spectra. We fitted the two spectra together with one template, one amplitude and a relative flux scale constrained to 10\%. A single-roll candidate of either disperser enters the secure sample if this joint fit classifies it as an ultracool dwarf, each disperser alone prefers the dwarf template of the joint fit by $\Delta\chi^2\ge2$, the two amplitudes satisfy Eq.~(\ref{eq:roll}), and the spectrum of the confirming disperser has $\snw\ge10$. The last condition matters because a $\Delta\chi^2$ of 2 from a spectrum without detected flux is no independent test: 17 candidates pass the other conditions with a grism $\snw$ below 10, among them the latest-type candidates of Sect.~\ref{sec:ydwarfs}, and we keep them in the single-roll list. A dwarf that passes the roll test within the grism alone is secure, as in the prism.

\subsection{Injections and controls}\label{sec:inj}

In each field we measured the completeness by adding synthetic spectra to the real pixels at the blank positions and processing them with the same extraction, threshold, classification and tests, with the template of the injected object removed from the library. The spectra are Lyman-break galaxies at $z=5$--7 and 13 dwarf templates from M7 to Y2 at $\je=19$--25\,mag, each dwarf injected once at a fixed position (unshifted) and once displaced by the proper motion that a disk dwarf at the corresponding distance acquires in two years. Where the source list is a Roman catalogue from the weeks of the prism exposures, only the unshifted injections apply. Programme 1042 received about 150,000 spectra, and its recovered fractions are given in a machine-readable table (Appendix~\ref{app:mrt}). In EDF-N, four kinds of real source served as controls for contamination: galaxies, quasars and stars with DESI DR1 spectra, and Gaia DR3 stars earlier than M5 (Sect.~\ref{sec:purity}).

\section{Ultracool dwarfs}\label{sec:ucd}

\subsection{The sample of programme 1042}\label{sec:sample}

Of the 1129 sources of programme 1042 that we classified as ultracool dwarfs, our flux and roll tests reject six in seven (Table~\ref{tab:counts}), and they remove L and T types far more often than late-M types: they keep fewer than one in ten of the L and T classifications, against two in five of the late-M ones, and none of those classified T8 or later. We therefore take most of the rejected sources to be galaxies whose overlapping traces resemble the broad bands of L and T dwarfs.

The 130 point-like sources that pass both tests form the secure sample of 100 late-M dwarfs (M7--M9.5), 18 L dwarfs and 12 T dwarfs (Fig.~\ref{fig:field}). Ninety-four of them, and all twelve T dwarfs, are absent from SIMBAD and from the published lists of ultracool dwarfs in this field \citep{DominguezTagle2025,Zerjal2026,Mohandasan2026,Kiwy2026,Tata2026,Zhang2024}; we call these new. Table~\ref{tab:counts} also counts the sources that pass both tests but are resolved by Euclid and those of the single-roll list; the machine-readable table includes all three lists (Appendix~\ref{app:mrt}). Photometric distances use absolute magnitudes $M(\je)$ that average the relation of \citet{Sanghi2024} with the $J$-band relation of \citet{Kirkpatrick2021} carried to $\je$ by model colours \citep{Phillips2020,Marley2021}; for Y dwarfs we used the median of the Y dwarfs within 20\,pc \citep{Kirkpatrick2021}, and for M7 and M9 dwarfs the values given in the note to Table~\ref{tab:counts}.

The late-M count depends most on the term $s$ of the roll test (Table~\ref{tab:sterm}). Without the term the late-M sample shrinks by half, because the amplitudes of bright dwarfs differ between the roll groups by more than their formal errors, whereas from $s=0.05$ on the counts barely change. We adopted $s=0.10$, close to the measured scatter at the $\snw$ of most secure dwarfs; the purity changes by at most 0.03 over all values of $s$.

\begin{deluxetable*}{lrrrrrrrrc}
\tablecaption{Ultracool dwarfs of programme 1042 through the tests.\label{tab:counts}}
\tablehead{\colhead{Type} & \colhead{Classified} & \colhead{+ flux} & \colhead{+ roll} & \colhead{Secure} & \colhead{Secure,} & \colhead{Resolved} & \colhead{Single} & \colhead{Single roll,} & \colhead{Purity of the}\\
 & & & & & \colhead{new} & & \colhead{roll} & \colhead{new} & \colhead{secure sample}}
\startdata
M7--M9.5 & 278 & 228 & 114 & 100 & 70 & 14 & 64 & 32 & 0.93 \\
L & 540 & 176 & 36 & 18 & 12 & 18 & 25 & 14 & 0.77 \\
T0--T7 & 210 & 43 & 12 & 12 & 12 & 0 & 6 & 4 & $\ge0.96$ \\
T8--T9 & 54 & 4 & 0 & 0 & 0 & 0 & 0 & 0 & \nodata \\
Y & 47 & 6 & 0 & 0 & 0 & 0 & 0 & 0 & \nodata \\
Total & 1129 & 457 & 162 & 130 & 94 & 32 & 95 & 50 & \\
\enddata
\tablecomments{Classified: sources classified as ultracool dwarfs; the next two columns count those kept by the flux test and then by the roll test. Purity: estimate of Sect.~\ref{sec:purity} (Table~\ref{tab:budget}); for T dwarfs, the 95\% lower bound. ``New'' means absent from SIMBAD and from the lists of \citet{DominguezTagle2025}, \citet{Zerjal2026}, \citet{Mohandasan2026}, \citet{Kiwy2026}, \citet{Tata2026} and \citet{Zhang2024}. Distances of M7 and M9 dwarfs use $M(\je)=11.5$\,mag and 12.3\,mag. Single-roll counts expected from the model of Sect.~\ref{sec:tdwarfs}: 14.1 L dwarfs (at most 18.7 for the allowed scale heights) and 4.8 T0--T7 dwarfs. The single-roll list excludes four sources removed on inspection: two poor fits of Y-dwarf templates (reduced $\chi^2$ near 80), a star of $\je=15.7$\,mag at the field edge, and a T-type spectrum in the halo of a bright star.}
\end{deluxetable*}

\begin{deluxetable*}{lccccccc}
\tabletypesize{\footnotesize}
\setlength{\tabcolsep}{3.5pt}
\tablecaption{Secure sample of programme 1042 and its purity for different values of the term $s$ of the roll test.\label{tab:sterm}}
\tablehead{\colhead{$s$} & \colhead{M7--M9.5} & \colhead{L} & \colhead{T} & \multicolumn{3}{c}{Purity} & \colhead{Resolved}\\
 & & & & \colhead{late-M} & \colhead{L} & \colhead{T} & \colhead{M / L}}
\startdata
0 & 53 & 13 & 12 & 0.90 & 0.77 & $\ge0.96$ & 11 / 11 \\
0.03 & 89 & 16 & 12 & 0.92 & 0.80 & $\ge0.96$ & 13 / 13 \\
0.05 & 95 & 18 & 12 & 0.93 & 0.80 & $\ge0.96$ & 13 / 15 \\
0.10 & 100 & 18 & 12 & 0.93 & 0.77 & $\ge0.96$ & 14 / 18 \\
0.15 & 100 & 18 & 12 & 0.93 & 0.77 & $\ge0.96$ & 14 / 18 \\
$s(\snw)$ & 98 & 18 & 12 & 0.93 & 0.77 & $\ge0.96$ & 14 / 18 \\
\enddata
\tablecomments{Eq.~(\ref{eq:roll}) with a constant $s$, or with the measured term $s(\snw)$ of Section~\ref{sec:tests} (0.13 below $\snw=50$, 0.09 to 100, 0.06 to 300 and 0.03 above). Purity: the estimates of Table~\ref{tab:budget} recomputed at each $s$, with the galaxy terms scaled with the number of resolved candidates, the M5--M6 term with the number of M7 dwarfs, and the blank-position term held at its value for $s=0.10$; for T dwarfs, the 95\% lower bound. Resolved: resolved late-M and L candidates, which set the galaxy term.}
\end{deluxetable*}

\subsection{Completeness and purity}\label{sec:purity}

The classification recovers T and Y dwarfs to $\je\approx24$\,mag (Fig.~\ref{fig:compl}; the recovered fractions are in Appendix~\ref{app:mrt}). Where the field has at least 13 exposures, at least 84\% of the unshifted T5 to Y1 dwarfs are classified as ultracool dwarfs to $\je=24.0$\,mag. L dwarfs are lost about half a magnitude earlier, because their smoother spectra need a higher S/N to beat galaxy templates, and M9 dwarfs near $\je=23$\,mag. Even bright dwarfs are lost a few per cent of the time, where bright overlapping traces mask a large part of their windows. The tests of the secure sample lower these fractions, mainly because part of the field has a single roll angle: at $\je=24$\,mag about 60\% of the injected T and Y0 dwarfs pass them. Displacement matters only for the nearest dwarfs. A Y0 dwarf of $\je=23$\,mag is at 17\,pc and moves by a median of eight pixels in two years, against half a pixel for a T5 dwarf of the same magnitude, and displaced Y0 dwarfs are recovered two thirds as often as unshifted ones, almost always through the displaced-trace search (Fig.~\ref{fig:compl}c).

The injections carry no Euclid morphology, so they do not count the dwarfs that the morphology test removes. Euclid flags many faint point sources as extended: almost a third of the M3--M6 dwarfs that the prism identifies near $\ie=26$\,mag have a point-like probability below 0.1, against none brighter than $\ie=24$\,mag, and all those fainter than $\ie=26$\,mag are flagged. Most L dwarfs at the distances of our sample are this faint, so we multiplied the completeness of each type by the probability that a point source of its $\ie$ passes the test, holding the measured fraction constant beyond $\ie=26$\,mag. At this rate the test removes 20\% of the L and 13\% of the T dwarfs of the model; because all the fainter M dwarfs are flagged, the true loss of L dwarfs may be up to twice as large (Sect.~\ref{sec:published}).

\begin{figure*}
\centering
\includegraphics{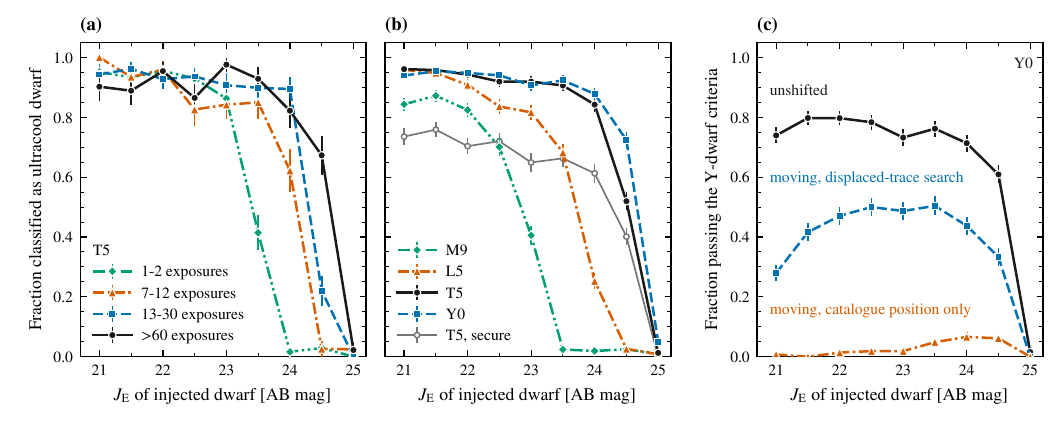}
\caption{Recovery of injected dwarfs against their $\je$. (a) Fraction of unshifted T5 dwarfs classified as ultracool dwarfs, in areas with different numbers of exposures. (b) The same for M9, L5, T5 and Y0 dwarfs where the field has at least 13 exposures, and the fraction of T5 dwarfs that are also in the secure sample. (c) Fraction of Y0 dwarfs selected by the Y-dwarf criteria of Section~\ref{sec:ydwarfs} in the same areas, unshifted and displaced by two years of disk proper motion, the latter with and without the displaced-trace search. Error bars are binomial.\label{fig:compl}}
\end{figure*}

Contamination of the secure sample comes from compact galaxies and, for late-M dwarfs, from earlier M dwarfs typed M7 (Table~\ref{tab:budget}). We modelled the galaxies with those that Euclid resolves: of the resolved sources at two roll angles, 32 pass the flux and roll tests, none of them with a T type (Table~\ref{tab:sterm} gives the late-M and L split). We applied this rate, as a function of $\je$, to the sources at two roll angles whose point-like probability is uncertain or unmeasured, and to the point-like sources that the prism classifies as galaxies. One blank position also passes the roll test, as an L4 dwarf at a synthetic $\je$ of 22.0\,mag; because the flux test lets such a pattern through only on a source of about that magnitude, it adds 0.6 false L dwarfs.

The M5--M6 dwarfs come in at the type boundary. Fits of the SpeX standards type seven of the 38 secure M7 dwarfs at catalogue positions (the 39th was extracted at a displaced position) as M5, and the $\ie-\je$ colours of these seven match those of Gaia M5 dwarfs and are bluer than those of M7.5 dwarfs. Compared with the rate of such early fits among the secure M8--M9.5 dwarfs, this indicates about five M5--M6 dwarfs in the late-M sample. With every term of Table~\ref{tab:budget}, the secure sample of programme 1042 is 93\% pure for late-M dwarfs, 77\% for L dwarfs and at least 96\% for T dwarfs. Some resolved candidates are dwarfs (Sect.~\ref{sec:published}), so the galaxy terms, and with them the L contamination, are more likely overestimates than underestimates.

\begin{deluxetable*}{lccc}
\tabletypesize{\footnotesize}
\tablecaption{Expected false dwarfs in the secure sample of programme 1042.\label{tab:budget}}
\tablehead{\colhead{Source of contamination} & \colhead{M7--M9.5} & \colhead{L} & \colhead{T0--T7}}
\startdata
Galaxies, point-like probability 0.1--0.5 or unmeasured & 1.7 & 2.8 & $<0.5$ \\
Galaxies among point-like sources & 0.5 & 0.7 & \nodata \\
Blank-sky patterns (one event in 4500 positions) & \nodata & 0.6 & \nodata \\
M5--M6 dwarfs typed M7 & 4.9 & \nodata & \nodata \\
Total & 7.1 & 4.1 & $<0.5$ \\
Secure dwarfs & 100 & 18 & 12 \\
Purity & 0.93 & 0.77 (0.69--0.81) & $\ge0.96$ \\
\enddata
\tablecomments{Galaxy terms: rate of resolved candidates (32 of 54,203 resolved sources) per resolved source in bins of $\je$, applied to 6922 sources of uncertain morphology and to 2147 point-like sources classified as galaxies, all at two roll angles; the two terms share the count of resolved candidates and are uncertain by about 30\%. For T dwarfs, with no resolved candidate, the first row gives the 95\% upper limit of both galaxy terms together. M5--M6 term: 68\% interval 2--8; one of the 31 Gaia M5--M5.5 dwarfs of the field is in the secure sample, as an M7 dwarf. Controls with known identities in EDF-N: 3034 DESI galaxies, 229 DESI quasars and 2896 Gaia stars earlier than M5 analysed. Purity: $1-$total/secure; for L dwarfs the 68\% interval from a Monte Carlo of the galaxy and blank terms; for T dwarfs the 95\% lower bound.}
\end{deluxetable*}

Objects of known identity in EDF-N confirm that the tests remove galaxies (Table~\ref{tab:budget}, note). The flux and roll tests eliminate all ten DESI galaxies classified as ultracool dwarfs, no DESI quasar or Gaia star earlier than M5 is classified as one, the four DESI stars so classified are late-M dwarfs, and one of the 8998 injected Lyman-break galaxies ends in the secure sample. The single-roll list, which lacks the roll test, is less pure. Its T dwarfs match the model, but its L dwarfs are nearly twice as many as expected, an excess with a probability of 0.006 (Table~\ref{tab:counts}), so about half of the single-roll L dwarfs may be contaminants.

We matched the catalogue positions of the extracted sources in all fields to SIMBAD and the lists used to identify new dwarfs (Table~\ref{tab:counts}). We propagated positions with measured proper motions to the source-list epoch and required a match within 1\arcsec. If two sources lay within that radius, the nearer had to be less than half as far away. Of 1372 stars and candidates with spectra, 998 reached $\snw\ge10$ and 71 of those had a published numerical subtype (Table~\ref{tab:literature}). Before the flux and roll tests, 24 of 46 comparable types at M7 and later agree within one subtype. The Roman types are earlier by a median of 1.0 subtype. Of the six stars with published M subtypes in programme 1042, 3 agree within half a subtype and 5 within one. The largest difference is M9 in the literature and M7 from the prism. For the six secure EDF-S dwarfs with photometric M types in Table~C.1 of \citet{Zhang2024}, the corresponding counts are 2 and 5.

\begin{deluxetable}{lrrrr}
\tabletypesize{\scriptsize}
\setlength{\tabcolsep}{3pt}
\tablecaption{Automatic Roman types compared with published types.\label{tab:literature}}
\tablehead{\colhead{Published type} & \colhead{Typed} & \colhead{Pairs} & \colhead{$\le0.5$} & \colhead{$\le1$}}
\startdata
Earlier than M & 19 & 14 & 0 & 1 \\
M & 26 & 25 & 11 & 19 \\
L and T & 26 & 24 & 5 & 8 \\
All & 71 & 63 & 16 & 28 \\
\tableline
M7 and later & 48 & 46 & 13 & 24 \\
M7 and later, restricted & 22 & 20 & 9 & 14 \\
M, programme 1042 & 6 & 6 & 3 & 5 \\
\enddata
\tablecomments{Typed counts stars with a numerical literature subtype and $\snw\ge10$. Pairs require a numerical type from the automatic fit as well. The final columns count absolute differences in subtypes, with ten subtypes per spectral class. For repeat observations we use the spectrum with the highest $\snw$ across all programmes. The last three rows overlap the rows above. The final row uses programme 1042 alone. The restricted subset excludes photometric types from \citet{Zhang2024} and types marked uncertain with a colon.}
\end{deluxetable}

\subsection{T dwarfs}\label{sec:tdwarfs}

\begin{figure*}
\centering
\includegraphics{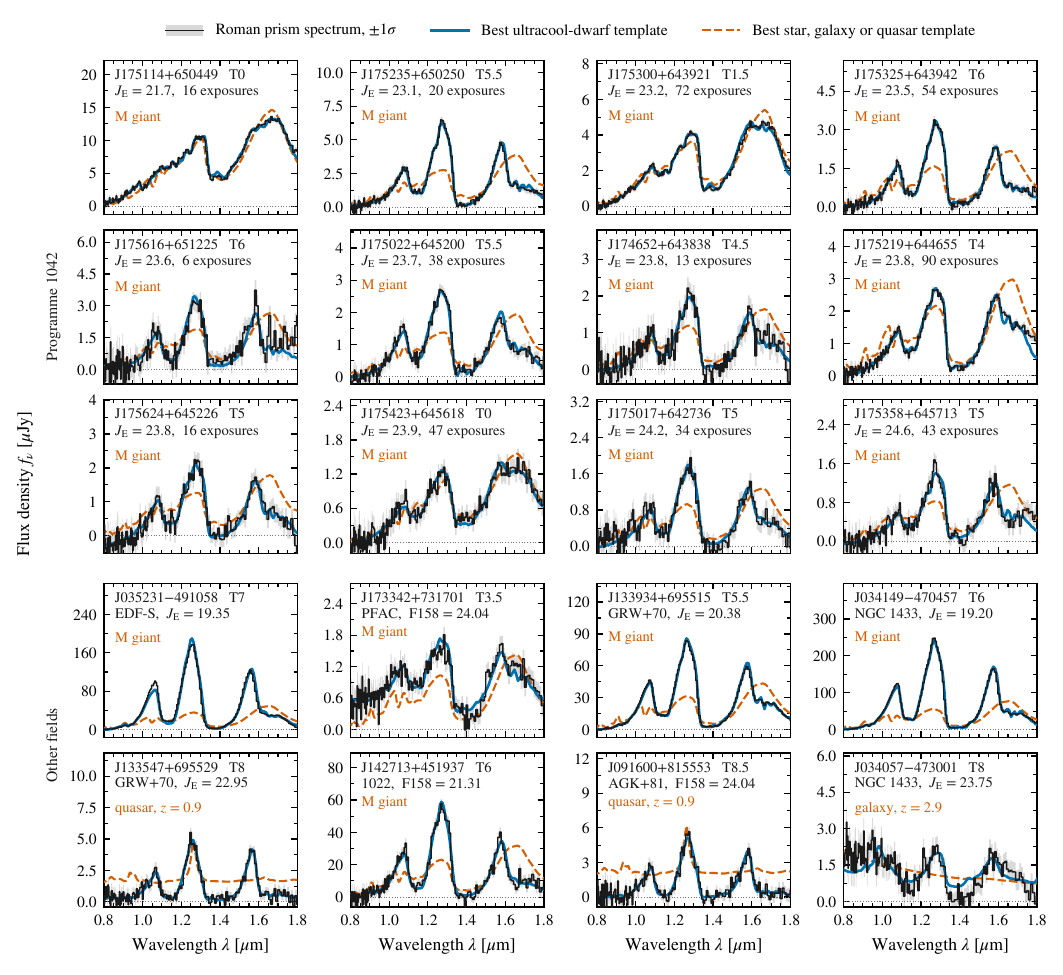}
\caption{Prism spectra of T dwarfs, with $1\sigma$ bands, the best ultracool-dwarf template (blue, solid) and the best star, galaxy or quasar template (vermilion, dashed). The vermilion label under the name gives the class of the dashed template: in 17 panels a late-M giant from the IRTF or SpeX libraries, in two a quasar composite at $z=0.9$, and in one a young star-forming galaxy at $z=2.9$. The top three rows show the 12 secure T dwarfs of programme 1042 in order of $\je$, from the exposures of that programme. The fourth row shows four secure T dwarfs of other fields: the published T7 dwarf of EDF-S, a T dwarf of the PFAC deep field, the T5.5 dwarf of the GRW+70 field that its grism spectrum makes secure, and the new T6 dwarf of the NGC 1433 field. The bottom row shows the T8 dwarf with one roll group in the GRW+70 field, the T6 dwarf observed in one exposure by programme 1022, the T8.5 candidate in the AGK+81 field, and the late-T candidate of the NGC 1433 field, whose best template is a T9 model but whose flux below 1\um\ comes from another source (Sect.~\ref{sec:ydwarfs}).\label{fig:tdwarfs}}
\end{figure*}

The twelve secure T dwarfs have types T0 to T6 and lie at 150--500\,pc (Fig.~\ref{fig:tdwarfs}). Ten of them are also secure in the search of all EDF-N programmes (Table~\ref{tab:tdwarfs}), whereas J175114.65+650449.0 and J175616.05+651225.5 have a single roll group there and are listed in Table~\ref{tab:tdwarfs2}; mark a identifies all twelve. Their spectra show the $Y$, $J$ and $H$ peaks separated by water absorption and, from T4 on, the methane edge at 1.6\um. Each roll group on its own prefers the dwarf template, by $\Delta\chi^2$ of at least 13, and the amplitudes at the two roll angles differ by at most 26\%. Photometry independent of the selection agrees: nine of the twelve are undetected by Euclid in the visible, and the other three have the red $\ie-\je$ colours of T dwarfs. Three have neighbours within 1.6\arcsec\ that may affect their spectra. The brightest also has a Euclid DR1 spectrum (Appendix~\ref{app:bgs}); for the other eleven the prism spectra are the first spectra.

The single-roll list adds six T-type spectra of similar quality, two of them published. The T6 dwarf J174556.40+645937.1 \citep{DominguezTagle2025} we type T6.5 at its catalogue position and T6 at a position 0.5\arcsec\ away, where its CatWISE proper motion has moved it in two years. J174710.97+645429.7, which we type T4.5, is a T-dwarf candidate of \citet{Kiwy2026}, who assign it type T2; it has a Euclid spectrum (Appendix~\ref{app:bgs}) and a WISE W2 detection \citep{Wright2010,Lang2014,Schlafly2019}.

The best template is an observed SpeX spectrum for 61 of the 78 objects in Tables~\ref{tab:tdwarfs} and \ref{tab:tdwarfs2} and an atmospheric model for 17. We refitted these spectra and the 314 L-type spectra with subsets of the same library. The T templates include 4 observed spectra flagged as metal poor and none flagged for low gravity. Among the T models, 98 have $\log g\le4.0$ and $|\mathrm{[M/H]}|\le0.25$ and 416 have $\mathrm{[M/H]}\le-0.5$. We compared each best fit with the best fit among observed spectra without peculiarity or gravity flags and models with $\log g\ge4.5$ and $|\mathrm{[M/H]}|\le0.25$. We divided the difference in $\chi^2$ by the larger of unity and $\chi^2_{\min}/(N_{\rm pix}-2)$. With correlated noise and few observed standards, these differences measure template preferences and cannot establish ages or abundances.

For all 40 secure T dwarfs the improvement with low gravity or low metallicity falls below $\Delta\chi^2=9$. Two spectra on the single-roll list favour low gravity by 11 and 12, and two blended spectra on that list (mark d) favour low metallicity by at least 9. Among 79 secure L dwarfs, 5 favour observed low-gravity templates by at least 9.

We measured proper motions between the Euclid DR1 and Roman epochs for the 50 T dwarfs of the four fields with Euclid data that also have a Roman image (Appendix~\ref{app:pm}, which gives their errors), and Tables~\ref{tab:tdwarfs} and \ref{tab:tdwarfs2} list them. The EDF-S T3 dwarf J035458.01$-$493048.9 moves by $194\pm19$\,mas\,yr$^{-1}$. Its photometric distance of $348\pm64$\,pc implies a tangential velocity of $320\pm67$\,km\,s$^{-1}$. Each Roman exposure places it 0.37\arcsec\ from the Euclid position, with no source visible at the earlier position. It is too faint for CatWISE, so a third epoch is needed to confirm the motion. The new T6 dwarf moves by $98.5\pm12.2$\,mas\,yr$^{-1}$, or 17\,km\,s$^{-1}$.

To compare the counts with the local population, we modelled the expected numbers. Our model combines the space densities of \citet{Kirkpatrick2021}, absolute magnitudes $M(\je)$ with a scatter of 0.4\,mag, a thin disk with the scale heights of \citet{Aganze2022b} plus a thick disk \citep{Juric2008}, the completeness of injected dwarfs that move with the disk, and the loss to the morphology test of Section~\ref{sec:purity} (Table~\ref{tab:volume} gives the parameters). The model gives the true dwarfs we should classify; the observed count also contains contaminants (Table~\ref{tab:budget}) and dwarfs typed into a neighbouring class, so we compared each count with a forward model of the observed number. It adds the expected contaminants, moves dwarfs between classes with the type errors of the injections, and propagates the uncertainties of the space densities, the completeness and the contamination by Monte Carlo (Table~\ref{tab:countmodel}). We expect 9.1 secure T0--T7 dwarfs against the 12 we find, a count reached or exceeded with a probability of 0.21, and the single-roll T dwarfs agree with the model as well. For types T8 and later the model predicts 0.3 secure dwarfs, where we find none. Over the range of scale heights that \citet{Aganze2022b} allow, the expectation runs from 6.3 to 12.8 secure T0--T7 dwarfs, which includes the twelve we find.

\begin{deluxetable*}{lrcrrrcl}
\setlength{\tabcolsep}{3pt}
\tabletypesize{\scriptsize}
\tablecaption{T dwarfs in all fields: secure sample.\label{tab:tdwarfs}}
\tablehead{\colhead{Name} & \colhead{AB mag} & \colhead{Type} & \colhead{$\snw$} & \colhead{$\Delta\chi^2$} & \colhead{$d$ (pc)} & \colhead{$\mu$ (mas\,yr$^{-1}$)} & \colhead{Best template}}
\startdata
\multicolumn{8}{l}{EDF-N ($\je$)} \\
J175232.63+644619.7 & 22.757 $\pm$ 0.016 & T6 & 75 & 4082 & 184 $\pm$ 42 & 107 $\pm$ 12 & J1627+3255 (T6) \\
J175428.25+644651.8 & 22.913 $\pm$ 0.017 & T2 & 36 & 434 & 257 $\pm$ 47 & \nodata & J1755+1803 (T2) \\
J175458.28+650041.7\textsuperscript{b} & 22.977 $\pm$ 0.016 & T3 & 54 & 799 & 266 $\pm$ 49 & 33 $\pm$ 5 & J1209$-$1004 (T3) \\
J175235.22+650250.7\textsuperscript{a} & 23.086 $\pm$ 0.019 & T5.5 & 51 & 3926 & 235 $\pm$ 49 & 38 $\pm$ 6 & J0516$-$0445 (T5.5) \\
J175300.53+643921.9\textsuperscript{a} & 23.196 $\pm$ 0.018 & T1.5 & 44 & 425 & 293 $\pm$ 54 & 12 $\pm$ 4 & J2030+0749 (T1.5) \\
J175325.40+643942.9\textsuperscript{a} & 23.531 $\pm$ 0.030 & T6 & 30 & 1898 & 262 $\pm$ 60 & 40 $\pm$ 6 & J1906+4508 (T6) \\
J175022.88+645200.4\textsuperscript{a} & 23.712 $\pm$ 0.034 & T5.5 & 22 & 912 & 313 $\pm$ 65 & 13 $\pm$ 6 & J1534$-$2952 (T5.5 sb) \\
J174652.00+643838.8\textsuperscript{a} & 23.791 $\pm$ 0.036 & T4.5 & 13 & 185 & 372 $\pm$ 78 & 32 $\pm$ 7 & J0830+0128 (T4.5) \\
J174930.26+643117.9 & 23.797 $\pm$ 0.025 & T2 & 32 & 454 & 387 $\pm$ 71 & 28 $\pm$ 5 & J0247$-$1631 (T2$\pm$1.5 sb) \\
J175219.03+644655.6\textsuperscript{a} & 23.829 $\pm$ 0.031 & T4 & 32 & 688 & 395 $\pm$ 74 & 31 $\pm$ 6 & J0819$-$0335 (T4) \\
J175624.50+645226.9\textsuperscript{a} & 23.836 $\pm$ 0.035 & T5 & 16 & 343 & 366 $\pm$ 86 & 24 $\pm$ 6 & PSO J076.7092+52.6087 (T5.0) \\
J175112.83+645822.8 & 23.874 $\pm$ 0.034 & T1 & 20 & 49 & 397 $\pm$ 73 & 33 $\pm$ 6 & J0837$-$0000 (T1) \\
J175423.21+645618.0\textsuperscript{a} & 23.948 $\pm$ 0.040 & T0 & 13 & 45 & 409 $\pm$ 78 & 23 $\pm$ 6 & J1402+0800 (T0.0 sb) \\
J175017.21+642736.9\textsuperscript{a} & 24.185 $\pm$ 0.045 & T5 & 14 & 377 & 415 $\pm$ 104 & 8 $\pm$ 6 & Elf Owl 1100/5.0/0.0 \\
J175358.72+645713.1\textsuperscript{a} & 24.593 $\pm$ 0.047 & T5 & 13 & 370 & 501 $\pm$ 125 & 20 $\pm$ 6 & Diamondback 1100/4.0/$-$0.5 \\
J175111.38+643652.2 & 24.853 $\pm$ 0.047 & T1 & 12 & 36 & 624 $\pm$ 116 & 19 $\pm$ 6 & J2052$-$1609 (T1$\pm$1 sb) \\
\multicolumn{8}{l}{EDF-S ($\je$)} \\
J035231.97$-$491058.8\textsuperscript{c} & 19.347 $\pm$ 0.003 & T7 & 352 & 2526 & 29 $\pm$ 8 & 143 $\pm$ 20 & Flame Skimmer 850/4.5/0.0 \\
J035458.01$-$493048.9\textsuperscript{h} & 23.557 $\pm$ 0.033 & T3 & 14 & 165 & 348 $\pm$ 64 & 194 $\pm$ 19 & ATMO 1200/4.0/0.0 \\
J035303.38$-$492107.4 & 23.611 $\pm$ 0.029 & T6 & 14 & 317 & 272 $\pm$ 90 & 23 $\pm$ 6 & J1627+3255 (T6) \\
J035409.88$-$490101.3 & 23.745 $\pm$ 0.033 & T3.5 & 13 & 159 & 380 $\pm$ 71 & 21 $\pm$ 6 & PSO J201.0320+19.1072 (T3.5) \\
J035331.10$-$490428.9 & 24.137 $\pm$ 0.041 & T6.5 & 11 & 128 & 298 $\pm$ 118 & 25 $\pm$ 7 & Elf Owl 900/4.5/0.0 \\
J035651.71$-$493122.2 & 24.204 $\pm$ 0.048 & T6 & 10 & 175 & 357 $\pm$ 119 & 11 $\pm$ 7 & J1624+0029 (T6) \\
\multicolumn{8}{l}{PFAC deep field (F158)} \\
J173245.61+730444.6 & 22.494 $\pm$ 0.004 & T6 & 98 & 4908 & 133 $\pm$ 32 & \nodata & J1225$-$2739 (T6 sb) \\
J173529.15+731732.5 & 23.536 $\pm$ 0.005 & T6 & 41 & 3783 & 216 $\pm$ 52 & \nodata & J1615+1340 (T6) \\
J173142.38+730946.7 & 23.569 $\pm$ 0.005 & T6.5 & 37 & 3807 & 183 $\pm$ 47 & \nodata & J0034+0523 (T6.5) \\
J173353.89+725707.2 & 23.819 $\pm$ 0.008 & T5.5 & 25 & 1558 & 280 $\pm$ 92 & \nodata & J1546$-$3325 (T5.5) \\
J173342.82+731701.0 & 24.040 $\pm$ 0.006 & T3.5 & 20 & 149 & 443 $\pm$ 97 & \nodata & PSO J201.0320+19.1072 (T3.5) \\
J173622.21+730924.3 & 24.418 $\pm$ 0.011 & T4.5 & 11 & 278 & 460 $\pm$ 120 & \nodata & J0559$-$1404 (T4.5) \\
\multicolumn{8}{l}{GRW+70 field ($\je$)} \\
J133934.18+695515.5\textsuperscript{g} & 20.381 $\pm$ 0.012 & T5.5 & 271 & 8476 & 68 $\pm$ 14 & 50 $\pm$ 18 & J1754+1649 (T5.5) \\
J133355.60+702512.3\textsuperscript{g} & 21.292 $\pm$ 0.014 & T5 & 64 & 2209 & 113 $\pm$ 22 & \nodata & J0742+2055 (T5) \\
J133846.60+701347.2\textsuperscript{g} & 21.354 $\pm$ 0.019 & T2.5 & 170 & 952 & 126 $\pm$ 23 & 40 $\pm$ 15 & J0136+0933 (T2.5) \\
J133711.20+702349.2 & 22.572 $\pm$ 0.034 & T2.5 & 44 & 413 & 220 $\pm$ 41 & 31 $\pm$ 11 & J0136+0933 (T2.5) \\
J134050.84+693322.5 & 22.667 $\pm$ 0.044 & T5 & 19 & 265 & 213 $\pm$ 50 & \nodata & J2318$-$1301 (T5) \\
J134100.66+695453.9 & 23.003 $\pm$ 0.058 & T4.5 & 20 & 302 & 259 $\pm$ 49 & 56 $\pm$ 18 & J0210+4008 (T4.5) \\
J133953.79+695141.7 & 23.619 $\pm$ 0.060 & T3 & 15 & 80 & 358 $\pm$ 67 & 19 $\pm$ 12 & J1209$-$1004 (T3) \\
J133942.13+703714.3 & 24.165 $\pm$ 0.081 & T6 & 15 & 327 & 352 $\pm$ 117 & \nodata & J0937+2931 \\
\multicolumn{8}{l}{NGC 1433 field ($\je$)} \\
J034149.11$-$470457.5 & 19.201 $\pm$ 0.007 & T6 & 797 & 5353 & 36 $\pm$ 8 & 98 $\pm$ 12 & J1627+3255 (T6) \\
J034319.17$-$470552.5 & 22.226 $\pm$ 0.042 & T5.5 & 44 & 2065 & 158 $\pm$ 33 & 44 $\pm$ 7 & J0516$-$0445 (T5.5) \\
J034145.54$-$472602.7 & 23.148 $\pm$ 0.059 & T5 & 17 & 326 & 266 $\pm$ 63 & 50 $\pm$ 10 & J0755+2212 (T5) \\
J034248.46$-$471150.3 & 23.804 $\pm$ 0.134 & T3 & 11 & 56 & 389 $\pm$ 76 & 48 $\pm$ 18 & J1415+5724 (T3$\pm$1 sb) \\
\enddata
\tablecomments{The EDF-N rows come from the search of all programmes. The field heading gives the band. Errors are $1\sigma$ estimates (Appendix~\ref{app:mrt}). $\snw$: the largest S/N of the $Y$, $J$ and $H$ windows. Typical type errors are 0.5 subtype at $\snw\ge20$ and by 1.0 subtype below. $\Delta\chi^2$: preference for the best dwarf template over the best star, galaxy or quasar template. Distances are photometric. $\mu$: Euclid DR1 to Roman proper motion (Appendix~\ref{app:pm}). Best template: SpeX spectrum, with type where shown (sb for spectral binary and pec for peculiar), or model with $T_\mathrm{eff}$ (K), $\log g$ and [M/H]. Positions, colours, numbers of exposures and type uncertainties are in the machine-readable version (Appendix~\ref{app:mrt}). Marks: (a) secure in programme 1042 alone (Sect.~\ref{sec:tdwarfs}); (b) in the single-roll list of programme 1042, where J175213.21+650608.3 was typed L6.5; (c) published: J174556 \citep[T6;][]{DominguezTagle2025}, J174710 \citep[T2 candidate;][]{Kiwy2026}, J175213 \citep[candidate;][]{Zerjal2026} and J035231 \citep[T7;][]{Zhang2024}; (d) accepted on inspection but possibly not a T dwarf, because the spectrum is noisy or includes light of another source; (e) one exposure, confirmed by its proper motion (Sect.~\ref{sec:fields}); (f) one roll group, outside both lists because one of its two catalogue entries flags it as extended (Sect.~\ref{sec:ydwarfs}); (g) one roll group in the prism, secure through its grism spectrum (Sect.~\ref{sec:grism}); (h) proper motion implying a tangential velocity above 100\,km\,s$^{-1}$. J034057.98$-$473001.9 has a best template of type T9 and is listed as T8 (Sect.~\ref{sec:ydwarfs}).}
\end{deluxetable*}

\begin{deluxetable*}{lrcrrrcl}
\setlength{\tabcolsep}{3pt}
\tabletypesize{\scriptsize}
\tablecaption{Single-roll T dwarfs and two cases listed separately. Columns and marks follow Table~\ref{tab:tdwarfs}.\label{tab:tdwarfs2}}
\tablehead{\colhead{Name} & \colhead{AB mag} & \colhead{Type} & \colhead{$\snw$} & \colhead{$\Delta\chi^2$} & \colhead{$d$ (pc)} & \colhead{$\mu$ (mas\,yr$^{-1}$)} & \colhead{Best template}}
\startdata
\multicolumn{8}{l}{EDF-N ($\je$)} \\
J174556.40+645937.1\textsuperscript{b,c} & 19.807 $\pm$ 0.003 & T6.5 & 203 & 468 & 40 $\pm$ 10 & \nodata & J1346$-$0031 (T6.5) \\
J174710.97+645429.7\textsuperscript{b,c} & 20.265 $\pm$ 0.004 & T4.5 & 178 & 3227 & 73 $\pm$ 14 & 40 $\pm$ 6 & J0559$-$1404 (T4.5) \\
J175213.21+650608.3\textsuperscript{b,c} & 21.232 $\pm$ 0.006 & T0 & 100 & 858 & 117 $\pm$ 22 & 16 $\pm$ 5 & PSO J342.3797$-$16.4665 (T0.0 pec) \\
J175114.65+650449.0\textsuperscript{a} & 21.736 $\pm$ 0.009 & T0 & 81 & 424 & 148 $\pm$ 28 & 18 $\pm$ 5 & PSO J149.1907$-$19.1730 (T0.0 pec) \\
J174616.15+643248.5\textsuperscript{b} & 22.830 $\pm$ 0.018 & T5 & 29 & 234 & 223 $\pm$ 45 & 40 $\pm$ 6 & Diamondback 1100/4.5/$+$0.5 \\
J175949.26+653709.4 & 22.885 $\pm$ 0.016 & T5.5 & 18 & 303 & 214 $\pm$ 60 & 11 $\pm$ 5 & J1546$-$3325 (T5.5) \\
J175735.01+650659.8\textsuperscript{b} & 22.937 $\pm$ 0.021 & T6 & 28 & 1261 & 208 $\pm$ 46 & 33 $\pm$ 6 & Elf Owl 1000/4.5/$-$0.5 \\
J175410.20+642719.4\textsuperscript{d} & 23.322 $\pm$ 0.024 & T5.5 & 13 & 123 & 262 $\pm$ 73 & 59 $\pm$ 7 & LOWZ 650/5.0/$-$0.5 \\
J180043.75+653303.3 & 23.355 $\pm$ 0.023 & T5 & 12 & 177 & 293 $\pm$ 69 & 10 $\pm$ 5 & J2318$-$1301 (T5) \\
J180210.30+653252.4 & 23.419 $\pm$ 0.029 & T6.5 & 11 & 105 & 210 $\pm$ 85 & 44 $\pm$ 7 & J2342+0856 (T6.5) \\
J175649.19+652728.0 & 23.529 $\pm$ 0.026 & T3.5 & 15 & 177 & 344 $\pm$ 64 & 3 $\pm$ 6 & J1750+1759 (T3.5) \\
J175616.05+651225.5\textsuperscript{a} & 23.638 $\pm$ 0.032 & T6 & 22 & 615 & 287 $\pm$ 76 & 31 $\pm$ 7 & Diamondback 1000/4.0/0.0 \\
J175512.21+643604.0\textsuperscript{b} & 23.861 $\pm$ 0.038 & T2.5 & 15 & 118 & 399 $\pm$ 74 & 7 $\pm$ 6 & J1106+2754 (T2.5 sb) \\
\multicolumn{8}{l}{EDF-S ($\je$)} \\
J035643.83$-$494032.8 & 22.561 $\pm$ 0.013 & T3 & 19 & 113 & 219 $\pm$ 40 & 32 $\pm$ 6 & Diamondback 1200/5.5/$-$0.5 \\
\multicolumn{8}{l}{PFAC deep field (F158)} \\
J173923.99+723919.5 & 22.003 $\pm$ 0.006 & T3 & 34 & 385 & 181 $\pm$ 34 & \nodata & Diamondback 1200/4.5/$+$0.5 \\
J173940.95+723603.8\textsuperscript{d} & 22.664 $\pm$ 0.011 & T3 & 20 & 56 & 246 $\pm$ 47 & \nodata & Diamondback 1200/4.0/0.0 \\
J173704.55+724507.8 & 23.609 $\pm$ 0.010 & T4 & 12 & 175 & 346 $\pm$ 81 & \nodata & J0819$-$0335 (T4) \\
\multicolumn{8}{l}{GRW+70 field ($\je$)} \\
J133619.05+700953.7 & 21.900 $\pm$ 0.024 & T6 & 71 & 4061 & 124 $\pm$ 29 & 21 $\pm$ 10 & J1225$-$1013 (T6) \\
J133859.12+705844.0 & 22.599 $\pm$ 0.042 & T2.5 & 27 & 183 & 223 $\pm$ 41 & \nodata & HN Peg B (T2.5) \\
J133547.23+695529.2 & 22.954 $\pm$ 0.048 & T8 & 20 & 731 & 84 $\pm$ 58 & \nodata & J0254+0223 (T8) \\
J133629.68+694524.0 & 23.145 $\pm$ 0.035 & T2 & 29 & 180 & 286 $\pm$ 53 & \nodata & J0247$-$1631 (T2$\pm$1.5 sb) \\
J134457.93+705102.9\textsuperscript{d} & 23.248 $\pm$ 0.058 & T3 & 13 & 39 & 302 $\pm$ 56 & \nodata & J1021$-$0304 (T3 sb) \\
J133729.72+702046.4 & 23.490 $\pm$ 0.068 & T6 & 18 & 457 & 257 $\pm$ 86 & 58 $\pm$ 20 & J1928+2356 (T6) \\
J133837.61+703531.3 & 23.632 $\pm$ 0.062 & T5.5 & 31 & 1098 & 302 $\pm$ 63 & 28 $\pm$ 14 & J2356$-$1553 (T5.5) \\
J133830.44+701430.9 & 24.034 $\pm$ 0.104 & T6.5 & 16 & 439 & 278 $\pm$ 113 & 37 $\pm$ 21 & J2301+0216 (T6.5) \\
J134040.83+703131.9 & 24.419 $\pm$ 0.176 & T5 & 10 & 91 & 463 $\pm$ 140 & \nodata & Bobcat 1100/4.5/0.0 \\
\multicolumn{8}{l}{NGC 1433 field ($\je$)} \\
J034211.99$-$474630.9 & 22.612 $\pm$ 0.043 & T4.5 & 15 & 178 & 216 $\pm$ 45 & 10 $\pm$ 6 & J0000+2554 (T4.5) \\
J034024.96$-$473328.5 & 22.772 $\pm$ 0.034 & T3 & 19 & 289 & 242 $\pm$ 45 & 20 $\pm$ 5 & Elf Owl 1200/5.0/0.0 \\
J034057.98$-$473001.9\textsuperscript{d} & 23.747 $\pm$ 0.056 & T8 & 12 & 39 & 121 $\pm$ 83 & 42 $\pm$ 9 & LOWZ 550/5.0/$-$1.0 \\
\multicolumn{8}{l}{AGK+81 field (F158)} \\
J092001.57+814938.0 & 22.856 $\pm$ 0.041 & T1.5 & 17 & 66 & 304 $\pm$ 59 & \nodata & J2215+2110 (T1.5 sb) \\
J092226.25+815850.4 & 23.152 $\pm$ 0.053 & T4 & 14 & 130 & 280 $\pm$ 66 & \nodata & J0819$-$0335 (T4) \\
J092124.93+813916.6 & 23.674 $\pm$ 0.069 & T5 & 20 & 630 & 298 $\pm$ 87 & \nodata & J1901+4718 (T5) \\
J092434.98+815238.4\textsuperscript{d} & 24.241 $\pm$ 0.132 & T6 & 10 & 118 & 315 $\pm$ 112 & \nodata & LOWZ 1000/5.0/$-$2.0 \\
\multicolumn{8}{l}{SMC outskirts (F158)} \\
J005918.09$-$700828.9 & 20.051 $\pm$ 0.010 & T0 & 80 & 812 & 89 $\pm$ 17 & \nodata & Gl 337CD (T0 sb) \\
J005636.90$-$703706.2 & 20.990 $\pm$ 0.017 & T0 & 24 & 170 & 138 $\pm$ 26 & \nodata & PSO J342.3797$-$16.4665 (T0.0 pec) \\
J005640.22$-$700955.3 & 22.780 $\pm$ 0.044 & T7.5 & 17 & 207 & 83 $\pm$ 45 & \nodata & Gliese 570D (T7.5) \\
\multicolumn{8}{l}{Listed separately, one exposure (e) or disputed extent (f) (F158)} \\
J142713.35+451937.7\textsuperscript{e} & 21.314 $\pm$ 0.021 & T6 & 49 & 1597 & 82 $\pm$ 19 & \nodata & Diamondback 1000/4.5/0.0 \\
J091600.63+815553.3\textsuperscript{f} & 24.038 $\pm$ 0.084 & T8.5 & 14 & 494 & 83 $\pm$ 63 & \nodata & J2226+0440 (T8.5) \\
\enddata
\end{deluxetable*}

\subsection{Late-M and L dwarfs}\label{sec:published}

The faintest secure late-M and L dwarfs of programme 1042 have $\je=23.6$\,mag and 24.2\,mag. Nearly all the late-M dwarfs and 13 of the L dwarfs have a Euclid DR1 spectrum, which provides a type from a second instrument (Appendix~\ref{app:bgs}).

The secure sample has 18 L dwarfs, where the model predicts 23.6 true L dwarfs (Table~\ref{tab:lgrid}) and the contamination budget adds about four false ones. The forward model therefore expects 28.7 (68\% interval 26.2--31.3), and a count of 18 or fewer has a probability of 0.03 (Table~\ref{tab:countmodel}); without the contaminants and the uncertainties it was 0.14. At the nominal loss and scale height the L dwarfs thus fall short at about the $2\sigma$ level. Four inputs could cause the shortfall. The loss to the morphology test beyond $\ie=26$\,mag is the least certain: with twice the measured loss the probability rises to 0.21. A scale height in the lower half of the allowed range gives 0.13, and one in the upper half makes the shortfall worse. The L completeness rests on three injected templates and falls at $\je=23.5$--24\,mag, where most of the model's L dwarfs lie, so a steeper fall would lower the prediction. Finally, the galaxy terms of the budget are more likely too high than too low (Sect.~\ref{sec:purity}). The space densities, with about 7\% uncertainty for the L dwarfs as a whole, cannot cause the shortfall unless they are biased high. The T dwarfs bound the loss from above, because if every dwarf fainter than $\ie=26$\,mag were flagged the model would predict half the secure T dwarfs we find and several resolved T-type candidates, where we find none. We conclude that the L count favours a loss between the measured value and twice it, or a scale height in the lower half of the allowed range; at this significance a real deficit of L dwarfs a few hundred parsecs from the plane cannot be excluded either.

The 32 resolved candidates are a mixture of dwarfs and galaxies. Their median $\ie$ is 26.3\,mag, where Euclid often flags stars as extended, and their colours match those of secure dwarfs of the same type. At the measured loss and at twice that loss, the model places between a third and two thirds of the 18 resolved L candidates among the dwarfs.

\begin{deluxetable*}{lcccccc}
\tabletypesize{\footnotesize}
\setlength{\tabcolsep}{3.5pt}
\tablecaption{Expected secure L dwarfs for different losses to the morphology test.\label{tab:lgrid}}
\tablehead{\colhead{Field} & \multicolumn{4}{c}{Loss} & \colhead{Scale} & \colhead{Found}\\
 & \colhead{none} & \colhead{measured} & \colhead{twice} & \colhead{all faint} & \colhead{heights} & }
\startdata
EDF-N, programme 1042 & 29.4 & 23.6 & 17.9 & 14.6 & 19.6--31.8 & 18 \\
EDF-N, all programmes & 32.2 & 25.8 & 19.4 & 15.3 & 21.5--34.8 & 24 \\
EDF-S & 15.4 & 12.5 & 9.6 & 8.5 & 10.5--16.7 & 8 \\
PFAC deep field & 12.1 & \nodata & \nodata & \nodata & 10.0--16.3 & 15 \\
GRW+70 field & 8.9 & 7.5 & \nodata & \nodata & 7.4--12.1 & 14 \\
\enddata
\tablecomments{Model of Section~\ref{sec:tdwarfs} at the nominal scale height of L dwarfs. Loss: none; the measured fraction of point sources flagged as extended at each $\ie$, held constant beyond $\ie=26$\,mag; twice that fraction; or every dwarf fainter than $\ie=26$\,mag flagged. In the PFAC deep field the source list does not use VIS morphology. In the GRW+70 field the measured loss of EDF-N is applied to its shallower VIS images as a variant; Table~\ref{tab:fieldcounts} gives the model without it. Scale heights: range of the prediction for the scale heights allowed by \citet{Aganze2022b}, at the measured loss (none in the last two fields). The nominal columns agree with Table~\ref{tab:fieldcounts} to within 1\%. In programme 1042, with every dwarf fainter than $\ie=26$\,mag flagged, the model predicts 5.9 secure T dwarfs (12 found) and 4.1 resolved T-type candidates (none found); at the measured loss and at twice that loss it places 5.8 and 11.6 dwarfs among the 18 resolved L candidates. In EDF-S the model accounts for at most seven of the 21 resolved L-type candidates. Among the L-type sources fainter than $\ie=26$\,mag that pass the flux and roll tests, 16 of 17 are resolved in EDF-S and 20 of 30 in EDF-N.}
\end{deluxetable*}

\begin{deluxetable*}{llcccc}
\tabletypesize{\footnotesize}
\setlength{\tabcolsep}{3pt}
\tablecaption{Observed and forward-modelled counts of secure dwarfs.\label{tab:countmodel}}
\tablehead{\colhead{Sample} & \colhead{Class} & \colhead{Found} & \colhead{True} & \colhead{Expected found} & \colhead{$P$}}
\startdata
Programme 1042 & L & 18 & 23.6 & 28.7 (26.2--31.3) & 0.03 \\
 & T0--T7 & 12 & 8.7 & 9.1 (8.5--9.8) & 0.21 \\
 & T8--T9 & 0 & 0.49 & 0.34 (0.31--0.36) & 0.71 \\
All prism fields & L & 69 & 65.9 & 80 (73--88) & 0.18 \\
 & T0--T7 & 37 & 27.0 & 28.9 (26.7--31.1) & 0.10 \\
 & T8--T9 & 0 & 1.94 & 1.34 (1.24--1.45) & 0.26 \\
\enddata
\tablecomments{True: expected true dwarfs of the class from the model of Sect.~\ref{sec:tdwarfs} at the measured loss to the morphology test and the nominal scale heights; for T8--T9 dwarfs in programme 1042 the loss lowers the 0.55 of Table~\ref{tab:volume} to 0.49, and over all fields the 1.94 of the model of Table~\ref{tab:volume} is scaled with the migration of programme 1042. Expected found: median and 68\% interval of the forward model, which adds the contaminants of Table~\ref{tab:budget} (in the other fields, one minus the purity of Table~\ref{tab:fieldcounts} times the count), moves dwarfs between classes with the type errors of injected dwarfs, and draws the space densities, the completeness and the contamination from their uncertainties; migration across M9.5/L0 is assumed to balance. $P$: probability of the found count or a more extreme one in the direction observed (fewer for L, more for T0--T7, none for T8--T9). In programme 1042, twice the measured loss gives $P=0.21$ for L dwarfs, and the lower and upper allowed scale heights give 0.13 and 0.001.}
\end{deluxetable*}

The late-M count is least certain at M7, where 39 of the 100 secure late-M dwarfs are typed, half a subtype from the M6.5 types that the classification does not accept. Because the one M7 template of the injection set is typed M4.5 by the other templates, we measured the completeness there with the 96 published ultracool dwarfs and candidates in the field with $\snw\ge10$, extracted at their Roman-epoch positions with neighbouring light masked and typed with the SpeX standards \citep{Kirkpatrick2010,Burgasser2006}. For those that also have a well-constrained type from their Euclid DR1 spectra, the two types agree in the median. The blind extraction finds nearly all of them and classifies as ultracool dwarfs three quarters of those that the targeted extraction types M7 or later, a fraction that rises from 62\% at M7--M7.5 to nearly all the L and T dwarfs.

\subsection{The other fields}\label{sec:fields}

\begin{figure}
\centering
\includegraphics{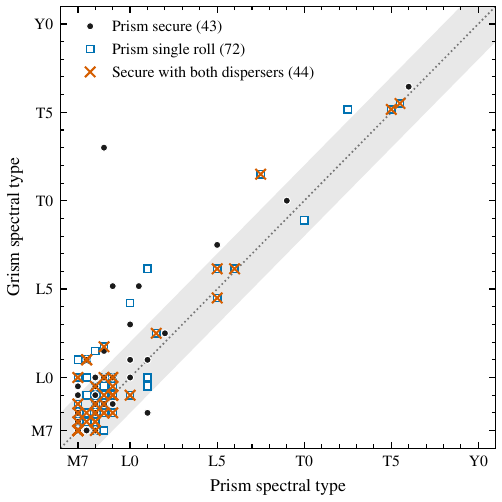}
\caption{Grism against prism spectral type for the \NTypeCmp{} sources with a grism spectrum of $\snw\ge10$ that the grism alone classifies as ultracool dwarfs: prism-secure dwarfs (filled circles) and prism single-roll candidates (open squares). Crosses mark 44 of the \NGrismUp{} single-roll candidates that the two dispersers together make secure (Sect.~\ref{sec:tests}); the grism spectrum of the other one alone prefers another class, and the joint fit of both spectra makes it a dwarf. The open square at prism type T2.5 and grism type T5 is J133846.60+701347.2, which passes the roll test within the grism (Sect.~\ref{sec:grism}). The 43 filled circles are the prism-secure dwarfs of Sect.~\ref{sec:grism} whose grism spectrum alone is classified as an ultracool dwarf. The grey band marks agreement within two subtypes.\label{fig:grismtypes}}
\end{figure}

With the other EDF-N programmes we can test how stable the sample of programme 1042 is. Our search of all 176 exposures finds 144 secure dwarfs, among them 103 of the 130 of Section~\ref{sec:sample} (Table~\ref{tab:repeat}). Of the others, a few have a single roll group in the combined data, because nearly all the added exposures belong to one group, and the rest are late-M dwarfs that fail one criterion, most often the roll test or the type boundary at M7. The L and T samples therefore repeat when exposures are added, whereas a fifth of the late-M sample depends on the exposures used.

\begin{deluxetable}{lc}
\tabletypesize{\footnotesize}
\tablecaption{The secure sample of programme 1042 in the search of all EDF-N programmes.\label{tab:repeat}}
\tablehead{\colhead{Dwarfs} & \colhead{Number}}
\startdata
Secure in programme 1042 & 130 \\
Secure again in all programmes & 103 \\
Single roll group in the combined data & 8 \\
Late-M dwarfs failing one criterion & 19 \\
Added by the other programmes & 41 \\
\quad of them T dwarfs & 6 \\
Secure in all programmes & 144 \\
\enddata
\tablecomments{All programmes: the 176 prism exposures of EDF-N (Table~\ref{tab:data}). The criteria most often failed are the roll test and the type boundary at M7.}
\end{deluxetable}

EDF-S, the PFAC deep field, the GRW+70 field and the one pointing of programme 1022 with two roll groups add the dwarfs of Table~\ref{tab:fieldcounts}. For the catalogue flag we also matched the photometric candidates of \citet{Zhang2024} out to 1.5\arcsec\ when the $J$ magnitudes agree after allowing for the Vega and AB zero points. This identifies three additional secure EDF-S dwarfs as previously catalogued candidates. The NGC 1433 field, the prism field that we processed from ramps, adds \NNGCSecure{}, all of them new, and its L and T counts agree with the model. The \NSecurePrismT{} T dwarfs that the prism finds in all fields compare with \ExpT{} true dwarfs expected, or 28.9 with contaminants and migration, a count reached or exceeded with a probability of 0.10 (0.04 for the true dwarfs alone; Table~\ref{tab:countmodel}). Most of the excess is in EDF-N, and because the allowed scale heights change the prediction by factors of 0.7--1.5, the T counts agree with the local density within that range. The model describes the prism selection only, so the dwarfs that the grism adds (Sect.~\ref{sec:grism}) are left out of these comparisons.

The L dwarfs of the prism agree with the model in sum, \NSecurePrismL{} against \ExpL{} true and 80 expected with contaminants ($P=0.18$), but not field by field (Table~\ref{tab:lgrid}). EDF-S has fewer L dwarfs than predicted and three times as many resolved L-type candidates as the model can account for. Its VIS images are as deep as those of EDF-N, yet nearly all of its faint L-type sources that pass the flux and roll tests are resolved, a larger share than in EDF-N with a probability of 0.03 of arising by chance. We therefore take most resolved L candidates of EDF-S to be galaxies that pass its weaker roll test, whose roll groups are only $10^\circ$ apart. The GRW+70 field has the opposite imbalance, more L dwarfs than expected even without any loss, an excess that the lower L purity of that field (Table~\ref{tab:fieldcounts}) largely accounts for.

Fields with one roll group give only single-roll candidates, \NSingle{} with those of the other fields (Appendix~\ref{app:mrt}). Their L types outnumber the model four- to sixfold, a larger excess than in the single-roll list of Section~\ref{sec:purity}, so most of them are contaminants.

Tables~\ref{tab:tdwarfs} and \ref{tab:tdwarfs2} list the \NTTable{} T-type spectra that we accept after inspecting each one: those of the secure samples, those with one roll group, and two shown separately, a T6 dwarf counted in the single-roll list from one exposure and the T8.5 candidate of Section~\ref{sec:ydwarfs}. For \NTTableFirst{} of them the Roman spectrum is the first classification. The prism types the published T7 dwarf of EDF-S \citep{Zhang2024} as T7, and the T6 dwarf seen in one exposure of programme 1022 is confirmed by its proper motion of 0.13\arcsec\,yr$^{-1}$ since the Legacy Surveys images \citep{Dey2019}.

The brightest new T dwarf, J034149.11$-$470457.5 in the NGC 1433 field, is a T6 dwarf of $\je=19.20$\,mag at about 36\,pc, brighter than the published T7 dwarf of EDF-S (Fig.~\ref{fig:tdwarfs}). Its spectrum has $\snw=800$, deep water and methane bands between the $Y$, $J$ and $H$ peaks, and each roll group prefers the T6 template by $\Delta\chi^2$ of several thousand; its $\ie-\je$ colour is that of a T dwarf. SIMBAD lists no object within 1\arcmin\ and no published ultracool dwarf lies within 2\arcmin. We found its spectrum displaced from its Euclid position by its proper motion (Sect.~\ref{sec:tdwarfs}), as expected for a dwarf this close; a parallax would fix its luminosity.

\begin{deluxetable*}{llrrrrrrccrr}
\tabletypesize{\footnotesize}
\tablecaption{Ultracool dwarfs in each field.\label{tab:fieldcounts}}
\tablehead{\colhead{Field} & \colhead{Disp.} & \multicolumn{4}{c}{Secure sample} & \multicolumn{2}{c}{Expected} & \multicolumn{2}{c}{Purity} & \colhead{Single} & \colhead{$V$(Y0)}\\
 & & \colhead{M7--M9.5} & \colhead{L} & \colhead{T} & \colhead{new} & \colhead{L} & \colhead{T0--T7} & \colhead{L} & \colhead{T} & \colhead{roll} & \colhead{(pc$^3$)}}
\startdata
EDF-N, programme 1042 & Prism & 100 & 18 & 12 & 94 & 23.6 & 8.7 & 0.81 & $\ge$0.97 & 95 & 1.69 \\
\tableline
EDF-N, all programmes & Prism & 104 & 24 & 16 & 104 & 25.6 & 9.7 & 0.86 & $\ge$0.96 & 206 & 2.48 \\
EDF-S & Prism & 53 & 8 & 6 & 41 & 12.4 & 5.8 & 0.70 & $\ge$0.96 & 16 & 1.33 \\
PFAC deep field & Prism & 41 & 15 & 6 & 62 & 12.1 & 4.0 & \nodata & \nodata & 96 & 1.30 \\
GRW+70 field & Prism & 34 & 14 & 5 & 53 & 8.9 & 4.4 & 0.76 & $\ge$0.90 & 108 & 1.80 \\
AGK+81 field & Prism & \nodata & \nodata & \nodata & \nodata & \nodata & \nodata & \nodata & \nodata & 77 & 0.32 \\
SMC outskirts & Prism & \nodata & \nodata & \nodata & \nodata & \nodata & \nodata & \nodata & \nodata & 98 & 0.20 \\
Programme 1022 pointings & Prism & 1 & 1 & 0 & 2 & 0.6 & 0.3 & \nodata & \nodata & 69 & 0.13 \\
NGC 1433 field & Prism & 26 & 7 & 4 & 37 & 6.3 & 2.8 & 0.88 & $\ge$0.99 & 23 & 0.54 \\
\tableline
Prism fields & & 259 & 69 & 37 & 299 & 65.9 & 27.0 & & & 693 & 8.10 \\
\tableline
EDF-N & Grism & 15 & 1 & 0 & 6 & \nodata & \nodata & \nodata & \nodata & 54 & $<$0.01 \\
GRW+70 field & Grism & 26 & 4 & 3 & 33 & \nodata & \nodata & \nodata & \nodata & $-$15 & $<$0.01 \\
AGK+81 field & Grism & 4 & 1 & 0 & 5 & \nodata & \nodata & \nodata & \nodata & 5 & $<$0.01 \\
1061 field & Grism & 4 & 3 & 0 & 7 & \nodata & \nodata & \nodata & \nodata & 2 & $<$0.01 \\
PFAC deep field & Grism & 4 & 0 & 0 & 4 & \nodata & \nodata & \nodata & \nodata & 16 & $<$0.01 \\
SMC outskirts & Grism & 1 & 1 & 0 & 2 & \nodata & \nodata & \nodata & \nodata & $-$1 & $<$0.01 \\
\tableline
All fields & & 313 & 79 & 40 & 356 & & & & & 754 & 8.10 \\
\enddata
\tablecomments{The first row is the primary sample. ``Prism fields'' sums the \NFieldsPrism{} prism fields below the first row. A grism row gives what the grism adds on its sky: prism single-roll candidates that the grism confirms (which leave the single-roll column, so it can be negative) and dwarfs absent from the prism lists. ``All fields'' counts every dwarf once. Disp.: disperser. Expected: secure L and T0--T7 dwarfs from the model of Sect.~\ref{sec:tdwarfs}. In EDF-N and EDF-S the expected numbers include the loss to the morphology test at the rate measured in programme 1042 (20\% of the L and 13\% of the T dwarfs); without it they are 29.4 and 10.0 in programme 1042, 31.9 and 11.2 in all EDF-N programmes, 15.4 and 6.7 in EDF-S, and \ExpLNoLoss{} and \ExpTNoLoss{} in all prism fields. Purity: estimates from the resolved-source rate and the blank positions, where the source list allows them, without the terms for point-like galaxies and M5--M6 dwarfs of Table~\ref{tab:budget}, which lower the L purity of programme 1042 from 0.81 to 0.77 and its T bound to 0.96; for T dwarfs, 95\% lower bounds. Single roll: candidates with one roll group. $V$(Y0): effective volume for Y0 dwarfs (Sect.~\ref{sec:ydwarfs}). The secure sample of all EDF-N programmes omits one source typed Y5 (Sect.~\ref{sec:ydwarfs}). In the NGC 1433 field the expected numbers do not include the loss to the morphology test.}
\end{deluxetable*}

\subsection{The grism as a second spectrograph}\label{sec:grism}

A second disperser, with a different dispersion and trace geometry, tests the prism types. For the \NTypeCmp{} sources with a grism $\snw\ge10$ that the grism alone classifies as ultracool dwarfs, the grism type is later by a median of 0.5 subtype, and the two types agree within two subtypes for \TypeWithinTwo\% and within one for \TypeWithinOne\% (Fig.~\ref{fig:grismtypes}). These include 43 of the \NSecWithGrism{} prism-secure dwarfs with a grism spectrum of $\snw\ge10$; for the other 30, nearly all prism M7 and M8 dwarfs at grism $\snw<30$, the grism spectrum alone prefers a star or galaxy template. Compared through the best dwarf template of each disperser, the types of \NSecGrismAgree{} of the \NSecWithGrism{} agree within two subtypes or their uncertainties, and those of \NSecGrismDisagree{} do not; five of these differ by 2.5--14.5 subtypes although the grism spectrum is classified as a dwarf. We kept the prism class for all of them.

Because the grism is shallow, it adds dwarfs mainly where the prism had only one roll angle (Table~\ref{tab:grismadd}). It makes \NGrismUp{} prism single-roll candidates secure under the two-disperser test of Section~\ref{sec:tests}, among them the first two secure dwarfs of the SMC outskirts, which the prism observed at one roll angle. Other dwarfs pass the roll test within the grism, nearly all in the GRW+70 field and in the 1061 field, which has no prism data. In all, the grism adds \NGrismAdd{} secure dwarfs. Three of them are bright T dwarfs of the GRW+70 field (note g of Table~\ref{tab:tdwarfs}). For one of them, J133846.60+701347.2, we adopt the prism type T2.5 over the grism type T5, because its shallow trough at 1.4\um\ favours an early T dwarf. Counting each source once, and including the \NNGCSecure{} dwarfs of the NGC 1433 field (Sect.~\ref{sec:fields}), all fields contain \NSecure{} secure dwarfs, \NSecureNew{} of them new, and \NSingle{} single-roll candidates.

\begin{deluxetable}{lcccc}
\tabletypesize{\footnotesize}
\setlength{\tabcolsep}{4pt}
\tablecaption{Secure dwarfs that the grism adds.\label{tab:grismadd}}
\tablehead{\colhead{Field} & \colhead{Two} & \colhead{Grism roll} & \colhead{Prism} & \colhead{Total}\\
 & \colhead{dispersers} & \colhead{test} & \colhead{confirms} & }
\startdata
EDF-N & 15 & 0 & 1 & 16 \\
GRW+70 field & 19 & 14 & 0 & 33 \\
AGK+81 field & 5 & 0 & 0 & 5 \\
1061 field & \nodata & 7 & \nodata & 7 \\
PFAC deep field & 4 & 0 & 0 & 4 \\
SMC outskirts & 2 & 0 & 0 & 2 \\
All grism fields & \NGrismUp{} & 21 & 1 & \NGrismAdd{} \\
\enddata
\tablecomments{Two dispersers: prism single-roll candidates that the grism confirms (Sect.~\ref{sec:tests}). Grism roll test: dwarfs that pass the roll test within the grism; two of the 14 in the GRW+70 field are prism single-roll candidates, and the 1061 field has no prism data. Prism confirms: a grism single-roll candidate confirmed by its prism spectrum. The two dwarfs of the SMC outskirts are J005419.97$-$702557.9 (M7) and J005634.94$-$701720.2 (L5, typed L4.5 by the grism). The totals are the grism rows of Table~\ref{tab:fieldcounts}.}
\end{deluxetable}

\subsection{No Y dwarf}\label{sec:ydwarfs}

A Y-dwarf candidate must have $\snw\ge10$ in the $J$ window; a classification as T8 or later with both observed and model templates; a preference of $\Delta\chi^2\ge9$ for templates of type Y0 and later over earlier ones; signal in both halves of the exposures; and less than 20\% of the $J$ and $H$ pixels masked. In programme 1042 one source qualifies, J175054.38+641631.1, whose best template is a 250\,K model, but its photometry excludes a Y dwarf: Euclid detects it in the visible with $\ie-\je=2.5$, several magnitudes bluer than a Y dwarf, its $\je-\he$ is redder than that of a Y0 dwarf, and Euclid flags it as extended, so we take it for a faint galaxy with a contaminated spectrum. In the search of all EDF-N programmes, J175230.53+645715.8 has a Y-type best template and passes the tests of the secure sample, but it lacks the water and methane bands of a Y dwarf and is a contaminant.

In the NGC 1433 field, J034057.98$-$473001.9 meets the Y-dwarf criteria in one roll group, while the best template of its combined spectrum is of type T9 at $\je=23.75$\,mag (Fig.~\ref{fig:tdwarfs}). Its $J$ and $H$ peaks lie between deep water bands, but its first roll group prefers the dwarf only by $\Delta\chi^2=4$, and its prism flux at the blue end, as high as at the $J$ peak and absent from the Euclid VIS image, comes from another dispersed source (Table~\ref{tab:j0340}). The unWISE images \citep{Lang2014,Schlafly2019} do not detect it in W2, although the $M_\mathrm{W2}$ relation of \citet{Kirkpatrick2021} places a Y0 dwarf at the distance that its $\je$ implies far above the detection limit, and a T9 dwarf above it as well. The source is therefore not a Y dwarf: it is either a T7--T8 dwarf at 100--120\,pc or a red compact galaxy, whose $\je-\he$ is redder than that of a T8 dwarf. We list it as a single-roll late-T candidate of type T8; a spectrum at 1--5\um\ would decide between the two.

\begin{deluxetable*}{lcl}
\tabletypesize{\footnotesize}
\setlength{\tabcolsep}{3pt}
\tablecaption{Photometric tests of the late-T candidate J034057.98$-$473001.9.\label{tab:j0340}}
\tablehead{\colhead{Quantity} & \colhead{Value} & \colhead{Comparison}}
\startdata
Prism flux, 0.80--0.95\um & 2\,$\mu$Jy & as high as at the $J$ peak \\
VIS flux, 0.55--0.9\um & $<0.05$\,$\mu$Jy & the prism flux there is from another source \\
W2 (Vega, $2\sigma$ limit) & $>18.25$ & \nodata \\
W2 predicted for a Y0 dwarf & 16.6 & $12\sigma$ above the measurement \\
W2 predicted for a T9 dwarf & 17.9 & $3\sigma$ above the measurement \\
$\je-\he$ & $+0.20\pm0.08$ & 0.7\,mag redder than a T8 dwarf \\
\enddata
\tablecomments{W2 from the unWISE images; predictions from the $M_\mathrm{W2}$ relation of \citet{Kirkpatrick2021} at the distance implied by $\je$ for each type.}
\end{deluxetable*}

Over all fields, a Y0 dwarf would be found within an effective volume of only \VolY{}\,pc$^3$ (Table~\ref{tab:volume}), to which the grism adds little because it is much shallower than the prism. The local density of Y0 dwarfs \citep{Kirkpatrick2021} implies \ExpY{} such dwarfs in this volume, so the null is expected, and the limit it sets on their density, \RhoYLim{}\,pc$^{-3}$ at 95\% confidence, is about \RhoYRatio{} times the local value. Area, more than depth, limits the volume: a Y0 dwarf is classified to $\je=24.5$\,mag in the deepest part of EDF-N, or 33\,pc, but over all prism fields together the volume equals that of a cone \ConeY{}\,pc deep. The volume uses injected dwarfs that move with the disk where the source list is from Euclid and unshifted ones where it is a Roman catalogue from the weeks of the prism exposures. With such images everywhere the volume would be half as large again (Table~\ref{tab:volume}), so a prism survey at the mean depth of these fields, with direct images at the same epoch, would find about one Y0 dwarf per \DegPerY{}\,deg$^2$.

Apart from that candidate, the latest types are a T8 dwarf of the single-roll list and a T8.5 candidate that fails the morphology test. The model predicts \ExpTLate{} secure dwarfs of types T8 and T9 over all fields, but the type errors move about a third of them to T7.5 or earlier, so finding none typed T8 or later has a probability of 0.26 (Table~\ref{tab:countmodel}). J133547.23+695529.2 in the GRW+70 field, whose second roll group has too few exposures for the roll test, shows the narrow $Y$, $J$ and $H$ peaks of a T8 dwarf at about 85\,pc; its grism spectrum has $\snw=1.1$ and cannot confirm it.

J091600.63+815553.3 in the AGK+81 field is the coolest object of the search. In ten exposures at one roll angle its spectrum has $\snw=14$, near-zero flux in the water and methane bands and a best template of type T8.5, which places it at about 80\,pc (Fig.~\ref{fig:tdwarfs}). The two F158 catalogues of the field disagree on its extent, although in both images its second moments equal those of point sources of its flux, and because one of them flags it as extended it fails the morphology test. A fainter source 0.5\arcsec\ away, detected in both images and absent from both catalogues, probably caused the flag. Its F158 magnitude, between those of a T9 and a Y0 dwarf at the distance of the candidate, makes it either a background galaxy or a cooler companion at about 40\,au, and a spectrum that includes both sources would decide.

\begin{deluxetable}{lcrccrcc}
\tabletypesize{\footnotesize}
\setlength{\tabcolsep}{3pt}
\tablecaption{Searched volume and expected numbers.\label{tab:volume}}
\tablehead{\colhead{Type} & \colhead{$n$} & \multicolumn{3}{c}{Programme 1042} & \multicolumn{3}{c}{All fields}\\
 & & \colhead{$V$} & \colhead{$N_\mathrm{exp}$} & \colhead{$N$} & \colhead{$V$} & \colhead{$N_\mathrm{exp}$} & \colhead{$N$}}
\startdata
L0--L9 & 5.4 & 1.5--14.1\textsuperscript{a} & 23.6 & 18 & 4.1--34.6\textsuperscript{a} & 65.9 & 69 \\
T0--T7 & 5.8 & 0.7--2.7\textsuperscript{a} & 8.7 & 12 & 2.1--8.1\textsuperscript{a} & 27.0 & 37 \\
T8 & 3.5 & 148 & 0.52 & 0 & 519 & 1.8 & 0 \\
T9 & 1.9 & 14 & 0.026 & 0 & 57 & 0.11 & 0 \\
Y0 & 1.25 & 1.7 & 0.002 & 0 & 8.1 & 0.010 & 0 \\
Y0.5--Y1.5 & 2.5 & 0.03 & 0.0001 & 0 & 0.15 & 0.0004 & 0 \\
\enddata
\tablecomments{All fields: the \NFieldsPrism{} prism fields, with the grism volume added for T8 to Y1.5 dwarfs; $N$ counts the dwarfs found with the prism, to which the grism adds 10 L and three T dwarfs. $n$: space density in $10^{-3}$\,pc$^{-3}$ \citep{Kirkpatrick2021}, summed over subtypes. $V$: effective volume in pc$^3$, the integral over the field of the completeness of injected dwarfs, weighted by the disk density relative to its local value. $N_\mathrm{exp}$: $nV$ for the secure sample; for L and T0--T7 dwarfs it includes the loss to the morphology test (Table~\ref{tab:fieldcounts}). $N$: number found. The Y rows use the Y-candidate criteria of Section~\ref{sec:ydwarfs}. Model parameters: thin-disk scale heights of 153\,pc for L and 175\,pc for T dwarfs, 119--324\,pc in the variants \citep{Aganze2022b}; thick-disk fraction 12\% \citep{Juric2008}. The NGC 1433 field contributes \VolYNGC{}\,pc$^3$ to the Y0 volume of all fields, and the grism \VolYGrism{}\,pc$^3$; with direct images at the epoch of the prism exposures in every field, the Y0 volume would be \VolYStatic{}\,pc$^3$.
\textsuperscript{a}\,Range over the subtypes, in $10^3$\,pc$^3$.}
\end{deluxetable}

\section{Discussion}\label{sec:disc}

\subsection{Depth and purity in Roman's slitless surveys}\label{sec:surveys}

In these fields light from uncatalogued sources limits prism spectra of faint point sources (Sect.~\ref{sec:noise}), and the comparison of two roll angles restores much of the purity that this light costs (Sect.~\ref{sec:purity}). The source list matters as much as the exposures: with a list from 66\,s Roman images of a crowded field, the noise in a window doubles and dwarfs are lost more than a magnitude brighter (Sect.~\ref{sec:f1017}). The 24 exposures of programme 1062, taken to demonstrate the observing strategy of the HLTDS, yield 67 secure dwarfs in EDF-S, although roll groups only $10^\circ$ apart let more galaxies through (Sect.~\ref{sec:fields}). We therefore expect the HLTDS, whose visits use many roll angles and whose direct images are taken with the spectra, to gain more depth from its long integrations than EDF-N did, because both properties allow the overlapping spectra to be modelled, as simulations of Roman slitless fields with several dispersion angles suggest \citep{Wold2024,Griggio2026}.

How many dwarfs the HLTDS will classify depends on how much of the lost depth better modelling of the scene can recover, which these data cannot measure. Table~\ref{tab:outlook} therefore lists the numbers expected under two assumptions that bracket it: that the depth grows as the square root of the exposure time, as for white noise, or that it stays at the EDF-N value for the same number of exposures. Both use the completeness of unshifted injections in the deepest part of EDF-N, the population model of Section~\ref{sec:tdwarfs}, and the tiers of \citet{Rose2021} and \citet{ROTAC2025}. Under either assumption the wide prism tier would contain 45--190 T0--T7 dwarfs with classifiable spectra but well under one Y dwarf, because the absolute magnitudes of Y dwarfs limit a survey of this depth to a few tens of parsecs (Sect.~\ref{sec:ydwarfs}).

\begin{deluxetable}{lrrcrrrr}
\tabletypesize{\footnotesize}
\setlength{\tabcolsep}{4pt}
\tablecaption{Dwarfs with classifiable spectra expected in the prism tiers of the HLTDS under two assumptions about depth.\label{tab:outlook}}
\tablehead{\colhead{Tier} & \colhead{Area} & \colhead{Time} & \colhead{Depth} & \colhead{L} & \colhead{T0--T7} & \colhead{T8--T9} & \colhead{Y}\\
 & \colhead{(deg$^2$)} & \colhead{(h)} & & & & & }
\startdata
Wide & 3.9 & 38 & $\sqrt{t}$ & 420 & 190 & 25 & 0.15 \\
 & & & EDF-N & 110 & 45 & 3.9 & 0.015 \\
Deep & 0.56 & 152 & $\sqrt{t}$ & 98 & 48 & 7.3 & 0.06 \\
 & & & EDF-N & 16 & 6.4 & 0.6 & 0.002 \\
\enddata
\tablecomments{Time: exposure per point. Depth: grows as the square root of the exposure time ($\sqrt{t}$), or stays as measured in EDF-N for the same number of exposures. Counts are for sources classified as ultracool dwarfs, before the tests of Sect.~\ref{sec:tests}. Y counts Y0--Y1.5.}
\end{deluxetable}

The grism spectra show what the High Latitude Wide Area Survey, which uses the grism, can do for ultracool dwarfs. Because confusion raises their window noise even more than in the prism, they are much shallower than the prism at the same number of exposures and lose part of the bright dwarfs (Sect.~\ref{sec:noise}). As a second spectrograph they are more useful: a spectrum at another dispersion confirms a candidate as a second roll angle does, and in the SMC outskirts, observed at one roll angle with each disperser, it gives the only secure dwarfs (Sect.~\ref{sec:grism}). A field observed with both dispersers can therefore reject the contaminated spectra of bright dwarfs without a second prism roll angle.

\subsection{What the samples show}\label{sec:samples}

All but five of the \NSecureT{} secure T dwarfs lie beyond 130\,pc, where the density of the thin disk has fallen to a fraction of its local value; the exceptions are the published T7 dwarf, the new T6 dwarf of the NGC 1433 field and three bright T dwarfs of the GRW+70 field. Their number agrees with the local space density within the range of scale heights that \citet{Aganze2022b} allow (Sect.~\ref{sec:fields}), a range too wide for these dwarfs to measure the scale height. In our fields the expected count grows roughly as the 0.7 power of the scale height, so Poisson noise alone would allow the wide prism tier of the HLTDS, with its 45--190 T0--T7 dwarfs (Table~\ref{tab:outlook}), to measure the scale height to 10--20\%, provided the local density and the completeness are known to better than that.

Field by field, the L counts show how the morphology test and the separation of the roll angles shape a sample. In EDF-N the test may remove up to twice the measured fraction of faint L dwarfs, while in EDF-S, with roll groups $10^\circ$ apart, resolved galaxies pass the roll test as L candidates (Sects.~\ref{sec:published} and \ref{sec:fields}). A survey of this depth has to model both effects before its L counts can constrain the disk.

The Y-dwarf search says more about survey design than about Y dwarfs: the 95\% limit on their density is \RhoYRatio{} times the local value. Because the depth of these data limits Y dwarfs to a few tens of parsecs (Sect.~\ref{sec:ydwarfs}), a sample of Y dwarfs beyond 20\,pc needs deeper data, such as the JWST imaging in which candidates have been found to 1--2\,kpc \citep{Hainline2026}.

We are measuring Euclid--Roman proper motions for a dedicated search for subdwarfs, using reduced proper motion to separate white dwarfs, subdwarfs and main-sequence dwarfs.

\subsection{Limitations}\label{sec:limits}

The largest uncertainties are in the late-M purity and in the L counts. About five of the secure late-M dwarfs are M5--M6 dwarfs typed M7 (Sect.~\ref{sec:purity}), or about eleven if the M7 dwarfs that the SpeX standards type M6 are counted as well, so the contamination of the M7 bin may be twice our estimate, and densities or luminosity functions built from that bin should allow for it. The loss to the morphology test beyond $\ie=26$\,mag is uncertain by a factor of two, which moves the expected L counts by up to 25\% and is the main reason they constrain the scale height only weakly (Sect.~\ref{sec:published}). The injections were placed away from catalogued sources, whereas about 5\% of real dwarfs have a neighbour close and bright enough to disturb their spectra, so the expected numbers are high by about that fraction. In the PFAC deep field, which contributes 66 of the \NSecure{} secure dwarfs, the source list does not allow the purity estimate that we derived elsewhere from resolved sources, so the purity there rests on the flux and roll tests as measured in the other fields.

\section{Conclusions}\label{sec:concl}

We calibrated, extracted and classified the first public Roman slitless spectra, the prism and grism exposures of \NFields{} fields, with field stars and imaging catalogues as the only references, and searched the prism spectra of \NExtractedShort{} million catalogued sources and their grism spectra, where they exist, for ultracool dwarfs. We developed the methods on programme 1042 in the Euclid Deep Field North and used the same procedure in the other fields.

\begin{enumerate}
\item Field stars fix the trace to a fraction of a pixel and the wavelength zero point of each detector, and they tie the flux scale to the Euclid $\je$ photometry with a scatter of 0.026\,mag, and the same scale holds within 0.1\,mag in the three other fields with Euclid photometry.
\item Light from uncatalogued sources sets the noise of faint spectra: in a spectral window it is 2--6 times the photon and read noise, with a long tail that puts 7\% of blank positions above the threshold. Comparing the spectra at two roll angles rejects most of the false dwarfs that this tail produces, and the depth grows much more slowly than for white noise.
\item In programme 1042 the secure sample contains 130 ultracool dwarfs, most of them new, with estimated purities of 93\% for late-M, 77\% for L and at least 96\% for T dwarfs; M5--M6 dwarfs typed M7 dominate the late-M contamination and compact galaxies the L contamination. In the deepest part of the field, injected T and Y dwarfs are classified to $\je\approx24$\,mag.
\item All fields together give \NSecure{} secure dwarfs, \NSecureNew{} of them new. The \NSecurePrismT{} T dwarfs found with the prism compare with \ExpTShort{} expected from the local space density and our completeness, or 29 once contaminants and type errors are modelled ($P=0.10$), and the \NSecurePrismL{} L dwarfs with 80 ($P=0.18$). In programme 1042 the 18 L dwarfs fall short of the 29 expected ($P=0.03$), which points to a larger loss to the morphology test, a lower scale height or an L completeness lower than modelled. For \NTTableFirst{} of the \NTTable{} T-type spectra that we accept, the Roman spectrum gives the first classification; the brightest new one is a T6 dwarf at about 36\,pc in the NGC 1433 field.
\item The grism reaches 1.6--3.1\,mag less deep than the prism at the same number of exposures, and for 30 of the \NSecWithGrism{} prism-secure dwarfs with a usable grism spectrum, mostly M7 and M8 dwarfs, the grism spectrum alone prefers another class; where both dispersers classify a source as an ultracool dwarf, the types agree within two subtypes for \TypeWithinTwo\% of the sources. As a second spectrograph it makes \NGrismUp{} single-roll candidates of the prism secure.
\item We found no Y dwarf: a Y0 dwarf would have been classified within \VolY{}\,pc$^3$, where the local density predicts \ExpY{}, and a prism survey at the mean depth of these fields, with direct images at the same epoch, would find about one Y0 dwarf per \DegPerY{}\,deg$^2$. The coolest object is a T8.5 candidate at about 80\,pc, with a fainter neighbour that may be a cooler companion.
\item The Euclid DR1 grism spectra of faint sources carry additive terms of a few $\mu$Jy that differ from object to object (Appendix~\ref{app:bgs}) and dominate the spectra of dwarfs fainter than $\je\approx22$\,mag.
\end{enumerate}

For Roman's High Latitude Time Domain Survey, these data show that prism spectra separate faint ultracool dwarfs from galaxies when the overlapping spectra are modelled with a deep source list and compared at more than one roll angle. The secure T dwarfs reach the part of the disk where its density has fallen to a fraction of the local value, and the wide prism tier would classify 45--190 T0--T7 dwarfs, enough to measure their scale height to 10--20\% if the completeness is known to that accuracy, but well under one Y dwarf.

\begin{acknowledgments}
This work is based on observations made with the Nancy Grace Roman Space Telescope, obtained from the Mikulski Archive for Space Telescopes (MAST) at the Space Telescope Science Institute, which is operated by the Association of Universities for Research in Astronomy, Inc., under NASA contract NAS~5-03127. It uses data from the Euclid mission of the European Space Agency; the Euclid Consortium acknowledges the European Space Agency and the many agencies and institutes that have supported the development of Euclid, listed at \url{https://www.euclid-ec.org}. It has made use of data from the ESA mission Gaia (\url{https://www.cosmos.esa.int/gaia}), processed by the Gaia Data Processing and Analysis Consortium (DPAC, \url{https://www.cosmos.esa.int/web/gaia/dpac/consortium}); funding for the DPAC has been provided by national institutions, in particular the institutions participating in the Gaia Multilateral Agreement. It uses data from the Dark Energy Spectroscopic Instrument (DESI), which is supported by the Director, Office of Science, Office of High Energy Physics of the U.S. Department of Energy and by the other funding agencies listed at \url{https://www.desi.lbl.gov/collaborating-institutions}. This research has made use of the NASA/IPAC Infrared Science Archive, which is funded by the National Aeronautics and Space Administration and operated by the California Institute of Technology; of services and data provided by the Astro Data Lab, part of the Community Science and Data Center Program of NSF NOIRLab, which is operated by the Association of Universities for Research in Astronomy, Inc., under a cooperative agreement with the U.S. National Science Foundation; of public data of the DESI Legacy Imaging Surveys, whose full acknowledgment is at \url{https://www.legacysurvey.org/acknowledgment}; of the SIMBAD database, operated at CDS, Strasbourg, France; of the SpeX Prism Library \citep{Burgasser2014}; and of NASA's Astrophysics Data System. NPB acknowledges International University, VNU-HCM for supporting this study. E. L. M. acknowledges support from the European Research Council (ERC) under the European Union's Horizon Europe programme through the Advanced Grant SUBSTELLAR (grant agreement No. 101054354). E.M. acknowledges research productivity grant number 319217/2025-6 awarded by CNPq, Brazil.

\textit{Data availability.} The Roman prism exposures are public at MAST under programmes 1015, 1016, 1017, 1022, 1028, 1033, 1034, 1042, 1062, 1084, 1088 and 1089, and the grism exposures under programmes 1012, 1013, 1014, 1033, 1036, 1042, 1048, 1061 and 1088, together with the F158 catalogues that serve as source lists outside the Euclid footprint. The Level~1 prism exposures of programme 1062 and the Level~2 grism exposures of programme 1061 are also included in the MAST collection \dataset[10.17909/jn6q-1t35]{https://doi.org/10.17909/jn6q-1t35}. The Euclid DR1 catalogues and spectra of the deep and wide surveys are public at the NASA/IPAC Infrared Science Archive, the DESI DR1 spectra and redshifts at \url{https://data.desi.lbl.gov}, Gaia DR3 at the ESA Gaia archive, and the Legacy Surveys catalogues at the Astro Data Lab. The machine-readable tables of Appendix~\ref{app:mrt} and a FITS table with the prism spectra of the dwarfs of programme 1042 found at their catalogue positions, including the spectra of each roll group and each half of the exposures, accompany this paper.
\end{acknowledgments}

\facilities{Roman (WFI), Euclid, Gaia, Mayall (DESI, Mosaic-3), WISE, MAST, IRSA, Astro Data Lab}

\software{romancal \citep{romancal}, astropy \citep{Astropy2013,Astropy2018,Astropy2022}, NumPy \citep{Harris2020}, SciPy \citep{Virtanen2020}, Matplotlib \citep{Hunter2007}, HEALPix \citep{Gorski2005} and healpy \citep{Zonca2019}, pandas, PyArrow}

\appendix

\section{Machine-readable tables}\label{app:mrt}

Four machine-readable tables accompany the paper. The first lists the 257 ultracool dwarfs of the secure sample, the resolved candidates and the single-roll list of programme 1042, with identifiers, positions, Euclid magnitudes, spectral types with uncertainties, numbers of exposures, $\snw$, $\Delta\chi^2$, photometric distances and a flag for new dwarfs (Sect.~\ref{sec:sample}). The second gives the recovered fractions of injected dwarfs in programme 1042 by type, motion, number of exposures and $\je$ (Sect.~\ref{sec:inj}). The third lists the \NSecure{} secure dwarfs and \NSingle{} single-roll candidates of all fields, with the disperser or dispersers that make each one secure and a flag for the single-roll T-type spectra that inspection rejected (\NSingleTRej{}) or left doubtful (\NSingleTDoubt{}), neither of which is in Table~\ref{tab:tdwarfs}. The fourth holds Tables~\ref{tab:tdwarfs} and \ref{tab:tdwarfs2} with positions, colours, numbers of exposures and type uncertainties. The first, third and fourth tables give errors on magnitudes and photometric distances. We converted the catalogue flux errors to magnitude errors using $\sigma_m=(2.5/\ln 10)\sigma_F/F$. For a type $t$ with error $\sigma_t$, we took the rms change in absolute magnitude at $t\pm\sigma_t$ in the distance band ($\je$ or F158), interpolating linearly and continuing the end slopes at the limits. We added this term, $\sigma_m$ and the intrinsic scatter of 0.4\,mag in quadrature and multiplied by $d\ln(10)/5$ to obtain the distance error. These linear estimates assume a single dwarf of the assigned type. They exclude blending and calibration systematics and become unreliable for poorly constrained types.

The prism spectra of the dwarfs of programme 1042 found at their catalogue positions are given in a FITS table, with the spectra of each roll group and each half of the exposures, the subtracted light of neighbours, the number of exposures in each pixel, and errors scaled by $k_\mathrm{pix}$.

\section{The same sources in the Euclid DR1 spectra}\label{app:bgs}

\begin{figure*}
\centering
\includegraphics{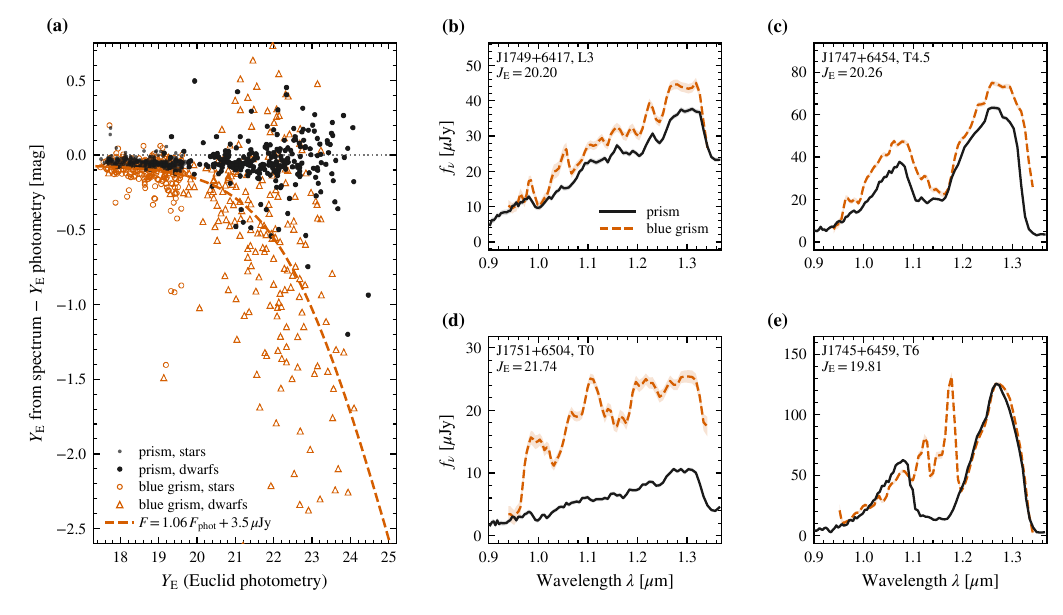}
\caption{Roman prism and Euclid DR1 blue-grism (BGS) spectra of the same sources. (a) Synthetic $\ye$ from each spectrum minus the Euclid $\ye$ photometry, for 255 stars and 242 ultracool dwarfs (226 with a measurable blue-grism $\ye$); filled symbols: prism; open symbols: blue grism. The dashed curve is the fitted relation between blue-grism and photometric flux. (b)--(e) Prism spectra (solid) and blue-grism spectra smoothed to the prism resolution (dashed), with $1\sigma$ bands, for the L3 dwarf J174938.69+641701.8 and the T4.5, T0 and T6 dwarfs discussed in the text. The prism spectrum in (e) was extracted at the position of the dwarf at the Roman epoch.\label{fig:bgs}}
\end{figure*}

The Euclid blue grism spans 0.93--1.36\um, where late-M, L and T dwarfs have their $Y$ and $J$ peaks and the 1.15\um\ water band, so sources observed by both instruments compare the prism with an independent spectrograph. We compared the DR1 blue-grism spectra of 255 of the isolated stars of Section~\ref{sec:flux} and of 242 dwarfs that the prism types M7 or later and that move by less than 0.1\arcsec\ between the epochs, after smoothing each DR1 spectrum to the resolution of the prism.

For bright stars both DR1 grisms are brighter than the prism, and therefore than the $\je$ photometry to which the prism is tied (Table~\ref{tab:dr1cmp}; Fig.~\ref{fig:cal}c). In shape, the prism's $Y/J$ flux ratio exceeds that of the blue grism by 8.5\%, because against the Euclid photometry the prism's ratio is slightly high and the blue grism's slightly low.

Toward fainter magnitudes the DR1 spectra gain an additive term (Fig.~\ref{fig:bgs}a). For the stars and dwarfs with a measurable blue-grism $\ye$, the blue-grism flux $f_\mathrm{BG}$ in the $\ye$ band and the photometric flux $f_Y$ follow
\begin{equation}
f_\mathrm{BG}=(1.06\pm0.01)\,f_Y+(3.5\pm0.3)\,\mu\mathrm{Jy},\label{eq:bgs}
\end{equation}
where both are flux densities per unit frequency, $F_\nu$; we converted the DR1 spectra, released in $F_\lambda$, to $F_\nu$ before every comparison, so all additive terms in this paper are in $F_\nu$ (a constant 3.5\,$\mu$Jy is $9\times10^{-19}$\,erg\,s$^{-1}$\,cm$^{-2}$\,\AA$^{-1}$ at 1.08\um). The median prism $\ye$, by contrast, is within 0.07\,mag of the photometry at every magnitude. The term is present in every 50\,nm window from 0.95 to 1.30\um, depends at most weakly on the position of the source in the field and is uncorrelated with the flux of bright neighbours, so we attribute it to background left in the released spectra. The red-grism spectra carry a similar term (Table~\ref{tab:dr1cmp}). The blue-grism term corresponds to an AB magnitude of 22.5, so it dominates the DR1 spectra of dwarfs fainter than $\je\approx22$\,mag, whereas at the blank positions of Section~\ref{sec:noise} the median prism flux in the $J$ window is zero within 0.03\,$\mu$Jy at every depth.

The term is the mean of offsets that differ from spectrum to spectrum. We measured the excess of each DR1 spectrum over the prism spectrum in 50\,nm windows for the 135 dwarfs whose prism flux in a window is below 10\,$\mu$Jy, where the multiplicative scale of the grisms hardly matters. Per dwarf, the blue-grism excess has a median of 2.4\,$\mu$Jy, and its spread from dwarf to dwarf (Table~\ref{tab:dr1cmp}) is far larger than the typical error of 0.14\,$\mu$Jy. The red-grism excess is larger and rises toward the red end of that grism, while the blue-grism excess hardly changes along the spectrum (Table~\ref{tab:dr1cmp}). In both grisms the object-to-object scatter, about 5\,$\mu$Jy, is as large as the term itself and does not correlate with $\je$. A positive offset of this kind, independent of the source flux and of bright neighbours and different for each spectrum, points to the step that removes the background and the modelled spectra of overlapping sources before extraction: in a deep field it leaves dispersed light of sources fainter than the catalogue, the same light that raises the noise of the prism spectra (Sect.~\ref{sec:noise}), although our comparison does not separate the sky subtraction from the contamination model. Because each spectrum carries its own offset, a single constant correction cannot remove it.

Where the term is small, the two instruments give similar types. For the late-M dwarfs whose blue-grism $\ye$ is less than 0.2\,mag above the photometry, fits of the SpeX standards over the common range give types that match within one subtype for about two thirds, with the blue-grism types one subtype later in the median, as their redder slope implies; for the L dwarfs, most of them fainter than $\je=22$\,mag and so dominated by the term, they rarely match (Table~\ref{tab:dr1cmp}). Of the three T dwarfs of Tables~\ref{tab:tdwarfs} and \ref{tab:tdwarfs2} with blue-grism spectra (Fig.~\ref{fig:bgs}c--e), the T4.5 dwarf has the same shape and type in both, and the spectrum of the fainter T0 dwarf ($\je=21.74$\,mag) is dominated by the term. The blue-grism spectrum of the published T6 dwarf peaks at 1.12--1.19\um, inside the water and methane band, where the prism spectrum, extracted at the dwarf's Roman-epoch position, shows absorption. The DR1 grism spectra of faint dwarfs therefore need the additive terms removed before their indices or types are used.

\begin{deluxetable*}{lcc}
\tabletypesize{\footnotesize}
\tablecaption{Euclid DR1 grism spectra compared with the Roman prism and the Euclid photometry.\label{tab:dr1cmp}}
\tablehead{\colhead{Quantity} & \colhead{Blue grism} & \colhead{Red grism}}
\startdata
Flux excess of bright stars over the prism & 8\% & 10--18\% \\
$Y/J$ ratio minus the photometric ratio (prism: $+4.7$\%) & $-3.5$\% & \nodata \\
Additive term, dwarfs ($\mu$Jy) & $3.5\pm0.3$\textsuperscript{a} & $5.4\pm0.4$ \\
Additive term, stars ($\mu$Jy) & $3.5\pm0.3$\textsuperscript{a} & $4.7\pm0.9$ \\
Excess per dwarf over the prism, median ($\mu$Jy) & 2.4 & 6.0 \\
\quad 16th--84th percentiles ($\mu$Jy) & $-1.7$ to 9.9 & 0.9 to 13.5 \\
Median excess along the spectrum ($\mu$Jy) & 1.9--3.3 & 5.0 (blue end) to 7.9 (1.7\um) \\
Types within one subtype of the prism, late-M & 33 of 52 & \nodata \\
Types within one subtype of the prism, L & 7 of 46 & \nodata \\
\enddata
\tablecomments{Flux and $Y/J$ ratio: bright isolated stars; the star-to-star scatter of the $Y/J$ difference between prism and blue grism is 5\%. Additive terms: fits of Eq.~(\ref{eq:bgs}) over the $\ye$ band (blue grism) and 1.25--1.65\um\ (red grism). Excess: DR1 minus prism flux in 50\,nm windows, for the 135 dwarfs with prism flux below 10\,$\mu$Jy in a window; typical error per dwarf 0.14\,$\mu$Jy (blue grism). Types: fits of the SpeX standards over the common range, for dwarfs whose blue-grism $\ye$ is less than 0.2\,mag above the photometry.
\textsuperscript{a}\,One fit to the stars and dwarfs together.}
\end{deluxetable*}

\section{Proper motions of the T dwarfs}\label{app:pm}

To measure proper motions we compared the Euclid DR1 positions of the T dwarfs in the four fields with Euclid data with their positions in Roman images taken in F106--F184 during the weeks of the spectra, using up to six exposures per dwarf. We fitted a circular Gaussian to every source of each Roman exposure and tied the positions to Gaia DR3 at the epoch of the exposure with a linear transformation, and we tied the Euclid positions to Gaia at the Euclid epoch with a local offset (Table~\ref{tab:pmcheck}). The Euclid epochs follow from the offsets of fast-moving Gaia stars. Gaia stars put through the same steps reproduce their Gaia motions with a scatter 1.25 times the formal errors, and we scaled the errors by this factor. The 50 dwarfs measured have a median error of 6.5\,mas\,yr$^{-1}$, and the six also measured by CatWISE2020 agree with our values. Faint extended galaxies scatter more, partly because their centroids shift with colour; if the dwarfs had errors that large, fewer than half of the motions that we find significant at $3\sigma$ would remain so.

\begin{deluxetable*}{lc}
\tabletypesize{\footnotesize}
\tablecaption{Tie and checks of the Euclid--Roman proper motions.\label{tab:pmcheck}}
\tablehead{\colhead{Quantity} & \colhead{Value}}
\startdata
Roman tie to Gaia DR3: stars per exposure, rms (median) & 69, 8.8\,mas \\
Euclid tie to Gaia DR3: stars per dwarf (median) & 284 \\
Euclid epochs & 2024.6--2025.3 \\
Baselines & 1.55--2.25\,yr \\
Gaia stars ($G=16$--21\,mag): median motion offset & $<0.2$\,mas\,yr$^{-1}$ \\
Gaia stars: scatter over formal error & 1.25 \\
Dwarfs measured; median error & 50; 6.5\,mas\,yr$^{-1}$ \\
CatWISE2020 comparison: dwarfs; largest difference & 6; $1.8\sigma$ \\
Extended galaxies: scatter over formal error & 1.8--3.8 \\
Motions above $3\sigma$: formal errors; galaxy-like errors & 32; 13 \\
\enddata
\tablecomments{Euclid epochs from Gaia stars moving faster than 40\,mas\,yr$^{-1}$; formal errors of the dwarfs are scaled by 1.25. Up to six Roman exposures per dwarf in F106--F184.}
\end{deluxetable*}

\newpage
\bibliographystyle{aasjournalv7}
\bibliography{refs}

\end{document}